\documentclass[11pt,a4paper]{article}
\usepackage{jheppub}
\usepackage[T1]{fontenc}
\usepackage[utf8]{inputenc}
\usepackage{mathtools,bm,booktabs,tabularx,array,microtype}
\usepackage{placeins}

\title{Boson stars in a vector--Kalb--Ramond hybrid model and quadrupole gravitational waveforms from extreme-mass-ratio orbits}
\author[1]{Jiang-Yu Lu,\note{ORCID: \href{https://orcid.org/0009-0002-7214-0187}{0009-0002-7214-0187}.}}
\author[2]{Heng Guo,\note{Corresponding author. ORCID: \href{https://orcid.org/0000-0002-6769-919X}{0000-0002-6769-919X}.}}
\author[3]{and Sen Huo\note{ORCID: \href{https://orcid.org/0009-0001-4427-4594}{0009-0001-4427-4594}.}}
\affiliation{School of Physics, Xidian University, Xi'an 710071, China}
\emailAdd{jiangyulu@stu.xidian.edu.cn}
\emailAdd{hguo@xidian.edu.cn}
\emailAdd{23201214844@stu.xidian.edu.cn}
\abstract{We study Lorentz-breaking effects on mini-boson stars and their extreme-mass-ratio orbital signals in a hybrid model coupling a dynamical unit timelike vector to a Kalb--Ramond two-form. We construct static spherical solutions with regular magnetic cores, derive the coupling condition for a finite asymptotic clock and sufficient conditions for positivity of the local principal part in selected magnetic backgrounds, and obtain the relation between Wald energy and geometric mass for conical asymptotics. Along the chosen coupling path, representative configurations develop off-center scalar peaks and local repulsive gravitational responses near the center, while two tracked low-frequency branches merge on a fixed-frequency slice. Geometric compactness increases with the path parameter on the selected fixed-frequency branches. Relative to a dissociation state comprising the regular scalar-free background at the same couplings and free bosons with the same particle number, higher-frequency configurations lose part of their energetic advantage, while the energy ordering reverses at the lowest sampled frequency. At fixed dimensionless orbital energy and angular momentum for each orbit class, both exterior grazing and core-penetrating orbits span wider radial ranges, but their coordinate eccentricities increase and decrease, respectively; exterior periapsis precession also changes from prograde to retrograde. Fixed-background quadrupole templates exhibit exterior bursts and sustained, modulated core-penetrating oscillations, with differences in orbital period and precession producing accumulating phase offsets and spectral changes. At the selected source scales and under the general-relativistic propagation prescription, both short signals have peaks above the Laser Interferometer Space Antenna reference curve, with band signal-to-noise ratios of order unity. Horizonless boson stars allow penetrating orbits to repeatedly probe their interior geometry, linking the core effects of symmetry-breaking fields to approximate radiation signals.}

\begin{document}
\maketitle
\flushbottom
\section{Introduction}
\label{sec:introduction}
Gravitational-wave observations offer a new way to study the strong-field dynamics of compact objects and test theories of gravity~\cite{AbbottEtAl2016GW150914,AbbottEtAl2017GW170817GRB,AbbottEtAl2016GW150914Tests,BertiEtAl2015Tests}. In theories with additional fields, the extra degrees of freedom can affect orbital motion by changing the equilibrium structure and spacetime geometry of a compact object, leaving corresponding signatures in its radiation. Connecting stellar structure, orbital dynamics and gravitational waveforms therefore helps us understand how new fields affect compact objects and identify signals that reflect their properties.

Local Lorentz symmetry is a fundamental symmetry of general relativity, but some string-field constructions allow tensor fields to acquire nonzero vacuum expectation values and spontaneously break this symmetry~\cite{KosteleckySamuel1989}. In this mechanism, the action remains Lorentz invariant, while the nonzero tensor vacuum selects preferred spacetime directions. The Standard-Model Extension and its gravitational generalization provide a systematic framework for describing the resulting low-energy effects~\cite{ColladayKostelecky1998,Kostelecky2004GravitySME}. To connect this possibility to compact objects, one must determine how the tensor vacuum changes spacetime geometry and how departures from the vacuum inside matter contribute to gravitational equilibrium.

The Kalb--Ramond (KR) field is an antisymmetric two-form tensor originally introduced in the study of string interactions~\cite{KalbRamond1974}. Its low-energy action, gauge interactions, dual descriptions and related quantum properties have been studied in earlier work~\cite{ChaplineManton1983,GreenSchwarz1984Anomaly,CallanEtAl1985BackgroundFields,FradkinTseytlin1985EffectiveFields,Sen1985HeteroticEquations,CallanKlebanovPerry1986,CremmerScherk1974,FreedmanTownsend1981,DeAlwisGrisaruMezincescu1987,Buscher1987BackgroundSymmetry,Buscher1988QuantumDuality,DuffVanNieuwenhuizen1980,AokiBeltranJimenezFigueruelo2023,AashishPanda2019QuantumLorentz}. A nonzero KR vacuum can spontaneously break Lorentz symmetry and modify spacetime geometry through its stress and nonminimal curvature couplings~\cite{AltschulBaileyKostelecky2010,Hernaski2016AntisymmetricLorentzBreaking}. The effects of KR and related fields on self-gravitating structures and spacetime geometry have been explored in various models~\cite{Seifert2010TensorMonopole,MavromatosSarkar2017KRMonopoles,MavromatosSarkar2018RegularizedKR,Ramazanoglu2019PFormGrowth,ChakrabortySenGupta2018,BowickEtAl1988AxionicBlackHoles,HorowitzStrominger1991BlackStrings,HorneHorowitz1992BlackString,Sen1992RotatingBlackHole,SenGuptaSur2001KRBackground,KarSenGuptaSur2003KRGeodesics,SurDasSenGupta2005DilatonAxion,LessaSilvaMalufAlmeida2020,YangChenDuanZhao2023KRBlackHoles,DuanZhaoYang2024ChargedKR,Asrat2025KalbRamondBoundary,GiddingsStrominger1988AxionTopology,LessaEtAl2021KRWormhole}, with further studies addressing perturbations~\cite{GuoTanLiu2024KRQuasinormal,BaruahEtAl2025KRMonopoleQNM,DengEtAl2026SlowRotatingKRQNM,XiaLongGongPanJing2026} and approximate gravitational waveforms~\cite{JuniorEtAl2025KRPeriodicOrbits} in these backgrounds. For objects with a matter distribution and a regular center, one must also determine how the KR field connects the interior core to the distant symmetry-breaking vacuum and how this field profile affects the equilibrium structure.

Boson stars provide a concrete self-gravitating system for studying the joint equilibrium of fields and gravity. In the simplest model, dispersion of a massive complex scalar field balances gravitational attraction to form a spatially localized, horizonless configuration~\cite{Kaup1968Geon,RuffiniBonazzola1969}. Scalar self-interactions, stellar fields with different spins and modifications of gravity give rise to a wider range of structures~\cite{ColpiShapiroWasserman1986,FriedbergLeePang1987ScalarSoliton,BritoEtAl2016ProcaStars,FinsterSmollerYau1999EinsteinDirac,GundersonJensen1993BransDicke,Torres1997ScalarTensorBosonStars,RuizEtAl2012,Evstafyeva2023ScalarTensorBosonStars,MasoFerrandoEtAl2021PalatiniBosonStars,BaibhavMaity2017HigherDerivative,IlijicSossich2020FTBosonStars}. We adopt mini-boson stars with only a scalar mass term to reduce the model dependence associated with matter self-interactions and focus on how the hybrid gravitational fields affect equilibrium branches and radial profiles. The coupled field equations and boundary conditions determine all field profiles and the metric from the regular center to the far region, allowing us to trace the connection between the interior fields and exterior geometry.

The absence of a horizon also allows orbital motion to probe the interior geometry of a boson star. When only gravitational interactions are considered, a small body can repeatedly pass through the star, allowing its radiation to carry geometric information that exterior orbits cannot directly sample. Such interior orbits, together with collision waveforms and tidal responses, have been used to study differences between boson stars and other compact objects~\cite{PalenzuelaEtAl2007HeadOn,KesdenGairKamionkowski2005HorizonlessInspiral,SennettEtAl2017TidalBosonStars}. Recent work in Bumblebee gravity further connected Lorentz-breaking changes in boson-star structure to extreme-mass-ratio orbits and approximate gravitational waveforms~\cite{LiuHuangWangYang2026}. That model uses a fixed-norm radial vector vacuum and retains a point defect at the center. Here we consider KR hybrid-field configurations with regular dynamical cores, focusing on how the symmetry-breaking field departs from its vacuum inside the star, contributes to equilibrium and affects exterior grazing and core-penetrating orbits differently.

The kinetic and constraint structures of two-form fields affect their dynamics, as discussed in field-theoretic and cosmological studies~\cite{Seifert2019SingularHamiltonians,HoriiMurataKobayashi2025,UnluturkRamazanoglu2024PFormEvolution,GermaniKehagias2009PInflation,KoivistoMotaPitrou2009,OhashiSodaTsujikawa2013TwoForm,AashishPadhyPandaRana2018,AashishPadhyPanda2019Instabilities,BeltranAlmeidaEtAl2019DarkEnergy,CapanelliEtAl2024KRParticles}. Potting proposed a constrained vector--two-form hybrid model whose Hamiltonian is bounded below in Minkowski spacetime~\cite{Potting2024StableLorentzTensor}. We build on this kinetic construction by introducing a soft potential that allows the magnetic amplitude to depart from its vacuum value, together with a nonminimal coupling between the two-form and the double-dual Riemann tensor~\cite{HeisenbergTrenkler2020}. The magnetic amplitude vanishes at the regular center and approaches a nonzero vacuum value in the far region, forming a dynamical core that participates in gravitational equilibrium alongside the bosonic matter.

Within this model, we use the far-field equations to determine the coupling condition for a finite asymptotic clock, give sufficient conditions for positivity of the local principal part in the selected parameter domain, and derive the relation between Wald energy and geometric mass for conical asymptotics. We then numerically construct spherical mini-boson stars along a common path in coupling space and analyze changes in their equilibrium branches, field profiles and geometric compactness. Using the resulting static configurations as backgrounds, we compare two classes of neutral bound orbits and construct approximate quadrupole waveforms, tracing how changes in the core and exterior geometry appear in orbital precession, time-domain modulation and spectral structure.

The remainder of this paper is organized as follows. Section~\ref{sec:model} introduces the model, field equations and boundary conditions. Section~\ref{sec:static_results} discusses the static configurations and their structural and energetic properties. Sections~\ref{sec:orbits} and~\ref{sec:waveforms} analyze neutral bound orbits and their approximate quadrupole waveforms, respectively. Section~\ref{sec:conclusions} summarizes the main results, with related derivations presented in the appendices.

\section{Model setup}
\label{sec:model}
\subsection{Field content and action}
\label{sec:action}

We consider a gravitational model coupling a dynamical unit timelike vector \(u^\mu\) to a real KR two-form \(B_{\mu\nu}\). Bosonic matter is described by a massive complex scalar field \(\phi\). We use the metric signature \((-+++)\) and natural units \(c=\hbar=1\).

Relative to the timelike vector satisfying \(u^\mu u_\mu=-1\), the electric and magnetic projections of the two-form are defined by

\begin{equation}
E_\alpha=u^\mu B_{\mu\alpha},
\qquad
M_\alpha=u^\mu\widetilde B_{\mu\alpha},
\end{equation}

where the Hodge dual of the two-form is

\begin{equation}
\widetilde B_{\mu\nu}
=\frac12\epsilon_{\mu\nu\rho\sigma}B^{\rho\sigma},
\qquad
\epsilon_{0123}=\sqrt{-g}.
\label{eq:kr_hodge_dual}
\end{equation}

With these definitions, the action is

\begin{equation}
S=\int d^4x\,\sqrt{-g}\left[
\frac D2R+\mathcal L_0
-\nabla_\mu\bar\phi\,\nabla^\mu\phi
-\mu^2|\phi|^2
+\frac{\xi_{\rm DD}}4
L_{\mu\nu\rho\sigma}B^{\mu\nu}B^{\rho\sigma}
\right].
\end{equation}
The field combinations used in the action are defined by

\begin{equation}
\begin{aligned}
V_\lambda{}^\mu&=\nabla_\lambda u^\mu,\\
W_{\lambda\alpha}&=u^\rho\nabla_\lambda B_{\rho\alpha},\\
Z_{\lambda\alpha}&=u^\rho\nabla_\lambda\widetilde B_{\rho\alpha},
\qquad M^2=M_\alpha M^\alpha.
\end{aligned}
\end{equation}
The curvature-independent hybrid-field Lagrangian is

\begin{equation}
\begin{aligned}
\mathcal L_0={}&
-\frac U2V_{\lambda\alpha}V^{\lambda\alpha}
-\frac{c_E}{2}W_{\lambda\alpha}W^{\lambda\alpha}
-\frac{c_M}{2}Z_{\lambda\alpha}Z^{\lambda\alpha}\\
&-V_{\rm KR}
+\Lambda(u^\alpha u_\alpha+1).
\end{aligned}
\end{equation}
The KR potential is

\begin{equation}
V_{\rm KR}
=\frac{\eta}{2}E_\alpha E^\alpha
+\frac{\lambda}{4}(M^2-v^2)^2.
\label{eq:kr_potential}
\end{equation}

Here \(D=(8\pi G_{\rm bare})^{-1}\) sets the gravitational normalization, \(U\) controls the kinetic term of the unit vector, and the Lagrange multiplier \(\Lambda\) enforces its unit norm. The complex scalar has mass \(\mu\), and an overbar denotes complex conjugation. We focus on mini-boson stars, retaining only the mass term in the scalar potential without scalar self-interactions. The scalar interacts with the vector and KR fields through the metric.

The KR derivative terms follow the vector--two-form kinetic construction\cite{Potting2024StableLorentzTensor}, with the electric and magnetic terms controlled by \(c_E\) and \(c_M\), respectively. Following the radial magnetic construction for two-form tensor monopoles\cite{Seifert2010TensorMonopole}, we consider a branch with a nonzero magnetic vacuum. Since a smooth center requires the radial magnetic amplitude to vanish, we adopt the potential above, which allows it to depart from the nonzero vacuum value.

For \(\eta>0\), \(\lambda>0\) and \(v\ne0\), its minima satisfy

\begin{equation}
E_\alpha=0,
\qquad
M_\alpha M^\alpha=v^2.
\label{eq:magnetic_vacuum}
\end{equation}

Writing \(X=M_\alpha M^\alpha-v^2\), we have at this vacuum

\begin{equation}
V_{\rm KR}=0,
\qquad
V_X\equiv\frac{\partial V_{\rm KR}}{\partial X}
=\frac{\lambda}{2}X=0.
\label{eq:vacuum_potential_conditions}
\end{equation}

In this vacuum, the unit timelike vector and nonzero magnetic projection select local temporal and spatial directions, respectively, so the full Lorentz symmetry is no longer preserved\cite{AltschulBaileyKostelecky2010,Potting2024StableLorentzTensor}. When the magnetic amplitude vanishes at the center, the potential energy remains finite at \(\lambda v^4/4\), consistent with a smooth core. Its radial profile is determined by the coupled field equations.

The final term in the action describes the nonminimal coupling between the KR field and curvature\cite{HeisenbergTrenkler2020}, with coupling coefficient \(\xi_{\rm DD}\). The double-dual curvature tensor is defined by

\begin{equation}
\begin{aligned}
L_{\mu\nu\rho\sigma}={}&
R_{\mu\nu\rho\sigma}
+R_{\mu\sigma}g_{\nu\rho}
+R_{\nu\rho}g_{\mu\sigma}
\\
&-R_{\mu\rho}g_{\nu\sigma}
-R_{\nu\sigma}g_{\mu\rho}
\\
&+\frac R2
\left(
g_{\mu\rho}g_{\nu\sigma}
-g_{\mu\sigma}g_{\nu\rho}
\right).
\end{aligned}
\end{equation}

Our curvature conventions are

\begin{equation}
\begin{aligned}
R^\rho{}_{\sigma\mu\nu}={}&
\partial_\mu\Gamma^\rho{}_{\nu\sigma}
-\partial_\nu\Gamma^\rho{}_{\mu\sigma}
\\
&+\Gamma^\rho{}_{\mu\lambda}
 \Gamma^\lambda{}_{\nu\sigma}
-\Gamma^\rho{}_{\nu\lambda}
 \Gamma^\lambda{}_{\mu\sigma}.
\end{aligned}
\label{eq:riemann_convention}
\end{equation}

\subsection{Covariant field equations}
\label{sec:covariant_equations}

Taking \(g^{\mu\nu}\), \(u^\mu\), \(B_{\mu\nu}\), \(\phi\), \(\bar\phi\) and \(\Lambda\) as independent variables, variation of the action with respect to the metric gives

\begin{equation}
D G_{\mu\nu}
=T^{(\phi)}_{\mu\nu}+T^{(X)}_{\mu\nu},
\qquad
G_{\mu\nu}=R_{\mu\nu}-\frac12g_{\mu\nu}R.
\end{equation}

The complex-scalar energy--momentum tensor is

\begin{equation}
\begin{aligned}
T^{(\phi)}_{\mu\nu}={}&
\nabla_\mu\bar\phi\,\nabla_\nu\phi
+\nabla_\nu\bar\phi\,\nabla_\mu\phi\\
&-g_{\mu\nu}
\left(
\nabla_\rho\bar\phi\,\nabla^\rho\phi
+\mu^2|\phi|^2
\right).
\end{aligned}
\end{equation}

The vector, KR field, unit constraint and curvature coupling provide the remaining gravitational source. Denoting their action by \(S_X\), we define the corresponding energy--momentum tensor through the full metric variation,

\begin{equation}
T^{(X)}_{\mu\nu}
=-\frac{2}{\sqrt{-g}}
\frac{\delta S_X}{\delta g^{\mu\nu}}
\bigg|_{u^\rho,B_{\rho\sigma},\Lambda}.
\end{equation}

This variation includes the metric dependence of the connection, Hodge dual and curvature tensor.

We decompose the contravariant components of its energy--momentum tensor as

\begin{equation}
T^{(X)\mu\nu}
=T_0^{\mu\nu}+T_\star^{\mu\nu}
+\xi_{\rm DD}T_{\rm DD}^{\mu\nu},
\end{equation}

where

\begin{equation}
\begin{aligned}
T_0^{\mu\nu}={}&
g^{\mu\nu}\mathcal L_0
+U\left(
V^\mu{}_\alpha V^{\nu\alpha}
-V_\alpha{}^\mu V^{\alpha\nu}
\right)
+2\Lambda u^\mu u^\nu\\
&+c_E\left(
W^\mu{}_\alpha W^{\nu\alpha}
+W_\alpha{}^\mu W^{\alpha\nu}
\right)\\
&+c_M\left(
Z^\mu{}_\alpha Z^{\nu\alpha}
+Z_\alpha{}^\mu Z^{\alpha\nu}
\right)\\
&+\eta E^\mu E^\nu
+\lambda(M^2-v^2)M^\mu M^\nu
-2\nabla_\lambda\mathcal J^{\lambda\mu\nu}.
\end{aligned}
\end{equation}

Here \(\mathcal J^{\lambda\mu\nu}\) denotes the connection-variation contribution, \(T_\star^{\mu\nu}\) arises from the metric response of the Hodge dual in the magnetic derivative and potential terms, and \(\xi_{\rm DD}T_{\rm DD}^{\mu\nu}\) is the curvature-coupling contribution. Their explicit expressions are given in appendix~\ref{sec:hybrid_stress}.

Variation with respect to the complex scalar and its conjugate yields the Klein--Gordon equations, while variation with respect to \(\Lambda\) gives the unit-vector constraint,

\begin{equation}
\begin{gathered}
(\Box-\mu^2)\phi=0,
\qquad
(\Box-\mu^2)\bar\phi=0,\\
u^\mu u_\mu=-1,
\qquad
\Box=\nabla_\lambda\nabla^\lambda.
\end{gathered}
\end{equation}

Variation with respect to \(u^\rho\) gives the unit-vector field equation,

\begin{equation}
\begin{aligned}
0={}&U\Box u_\rho+2\Lambda u_\rho\\
&-c_E W^{\lambda\alpha}\nabla_\lambda B_{\rho\alpha}
-c_M Z^{\lambda\alpha}\nabla_\lambda\widetilde B_{\rho\alpha}\\
&-\eta E^\alpha B_{\rho\alpha}
-\lambda(M^2-v^2)M^\alpha\widetilde B_{\rho\alpha}.
\end{aligned}
\end{equation}

Its projection along \(u^\rho\) determines the multiplier \(\Lambda\), while the orthogonal projection describes the unit-vector dynamics. To write the KR equation, we define the derivative momentum of the two-form,

\begin{equation}
\mathcal K^{\lambda\mu\nu}
=c_Eu^{[\mu}W^{\lambda\nu]}
+\frac{c_M}{2}Z^{\lambda\alpha}u^\rho
\epsilon_{\rho\alpha}{}^{\mu\nu}.
\end{equation}

Antisymmetrization includes a factor of \(1/2\),
\(A^{[\mu}C^{\nu]}=(A^\mu C^\nu-A^\nu C^\mu)/2\).
Variation with respect to \(B_{\mu\nu}\) then gives

\begin{equation}
\begin{aligned}
0={}&\nabla_\lambda\mathcal K^{\lambda\mu\nu}
-\eta u^{[\mu}E^{\nu]}\\
&-\frac{\lambda}{2}(M^2-v^2)M^\alpha u^\rho
\epsilon_{\rho\alpha}{}^{\mu\nu}\\
&+\frac{\xi_{\rm DD}}{2}
L^{\mu\nu\rho\sigma}B_{\rho\sigma}.
\end{aligned}
\end{equation}

\subsection{Static configurations and parameter choice}
\label{sec:static_configurations}

We consider static, spherically symmetric boson stars and use the areal radius \(r\) as the radial coordinate. The metric is

\begin{equation}
ds^2=-a(r)^2dt^2+\frac{dr^2}{N(r)}+r^2d\Omega^2.
\label{eq:static_metric}
\end{equation}
Here \(d\Omega^2=d\theta^2+\sin^2\theta\,d\varphi^2\), and a sphere of radius \(r\) has area \(4\pi r^2\). The function \(a(r)\) determines the gravitational redshift of static observers, whose proper time satisfies \(d\tau_{\rm stat}=a(r)\,dt\). The function \(N(r)\) describes the radial geometry, with radial proper-distance element \(d\ell=dr/\sqrt{N(r)}\).

The unit vector is aligned with the static time direction,

\begin{equation}
u=a(r)^{-1}\partial_t.
\label{eq:aligned_unit_vector}
\end{equation}
Its coordinate components are \(u^\mu=(a^{-1},0,0,0)\), coinciding with the four-velocity of static observers. Together with \(g_{tt}=-a^2\) in eq.~\eqref{eq:static_metric}, this choice automatically satisfies the unit constraint \(u^\mu u_\mu=-1\).

Relative to this unit vector, the KR two-form takes the purely magnetic form

\begin{equation}
B_{\theta\varphi}=r^2b(r)\sin\theta.
\end{equation}
Here \(r^2\sin\theta\) is the factor in the spherical area element, and \(b(r)\) describes the radial magnetic amplitude. Antisymmetry gives \(B_{\varphi\theta}=-B_{\theta\varphi}\), with all remaining components zero. The electric projection \(E_\alpha=u^\mu B_{\mu\alpha}\) therefore vanishes relative to the unit vector in eq.~\eqref{eq:aligned_unit_vector}. The magnetic amplitude \(b(r)\) satisfies \(b(0)=0\) at the center and approaches the vacuum amplitude \(v\) at large radius.

The complex scalar has harmonic time dependence,

\begin{equation}
\phi=e^{-i\omega t}\psi(r).
\end{equation}
Here \(\psi(r)\) is its real radial amplitude, and \(\omega\) is the oscillation frequency with respect to coordinate time \(t\). Phase factors from the scalar and its complex conjugate cancel in the energy--momentum tensor, leaving it static and hence compatible with the assumed geometry.

Substituting the metric in eq.~\eqref{eq:static_metric} into the definition of the Ricci tensor gives its nonzero components,

\begin{equation}
\begin{aligned}
R_{tt}
&=a\left[
Na''+\left(\frac{N'}2+\frac{2N}{r}\right)a'
\right],\\[3pt]
R_{rr}
&=-\frac{a''}{a}
-\frac{N'a'}{2Na}
-\frac{N'}{Nr},\\[3pt]
R_{\theta\theta}
&=1-N-\frac{rN'}2-\frac{rNa'}a,\\[3pt]
R_{\varphi\varphi}
&=\sin^2\theta\,R_{\theta\theta},
\end{aligned}
\end{equation}
Primes denote derivatives with respect to the radial coordinate \(r\). Contraction gives the Ricci scalar,

\begin{equation}
R
=-\frac{2Na''}{a}
-\left(N'+\frac{4N}{r}\right)\frac{a'}a
-\frac{2N'}r
+\frac{2(1-N)}{r^2}.
\end{equation}
Using \(G^\mu{}_\nu=R^\mu{}_\nu-\tfrac12\delta^\mu{}_\nu R\), the mixed components of the Einstein tensor are

\begin{equation}
\begin{aligned}
G^t{}_t
&=\frac{N-1}{r^2}+\frac{N'}r,\\[3pt]
G^r{}_r
&=\frac{N-1}{r^2}+\frac{2Na'}{ra},\\[3pt]
G^\theta{}_\theta
&=N\left(\frac{a''}{a}+\frac{a'}{ra}\right)
+\frac{N'}2\left(\frac{a'}a+\frac1r\right),\\[3pt]
G^\varphi{}_\varphi
&=G^\theta{}_\theta.
\end{aligned}
\end{equation}
All off-diagonal components vanish.

{\emergencystretch=1em
Using \(\mu^{-1}\) as the spacetime coordinate scale and the gravitational scale \(\Phi_*=\allowbreak(32\pi G_{\rm bare})^{-1/2}\) to normalize field amplitudes, we define\par}

\begin{equation}
\begin{aligned}
\hat r&=\mu r,\qquad
\hat t=\mu t,\qquad
\hat\omega=\omega/\mu,\\
\hat b&=b/\Phi_*,\qquad
\hat\psi=\psi/\Phi_*.
\end{aligned}
\label{eq:dimensionless_coordinates_fields}
\end{equation}

The corresponding parameters are

\begin{equation}
\begin{aligned}
\hat D&=D/\Phi_*^2=4,\qquad
\hat U=U/\Phi_*^2,\qquad
\hat v=v/\Phi_*,\\
\hat\eta&=\eta/\mu^2,\qquad
\hat\lambda=\lambda\Phi_*^2/\mu^2.
\end{aligned}
\label{eq:dimensionless_parameters}
\end{equation}

The quantities \(c_E\), \(c_M\) and \(\xi_{\rm DD}\) remain unchanged. Substitution into the action gives \(S=\mathcal C\widehat S\), where \(\mathcal C=\Phi_*^2/\mu^2\) and the scalar mass in \(\widehat S\) is unity. The overall factor does not affect the classical field equations, but must be retained when restoring physical energies and particle numbers.

Unless stated otherwise, hats on dimensionless quantities are omitted. The scalar frequency and conserved energy associated with time translations both depend on the normalization of the time coordinate. We select configurations whose temporal metric function approaches a finite, nonzero constant at large radius, and require \(b\to v\) and \(\psi\to0\). Substituting these conditions into the metric equation and radial constraint gives, at leading order,

\begin{equation}
\xi_{\rm DD}=-c_M,\qquad
N_\infty=\frac{D}{D-c_Mv^2}.
\end{equation}

This asymptotic relation links the curvature coupling to the magnetic kinetic coefficient. Within the action family satisfying it, we parameterize the additional-field terms by a common scale. Fixing \(D=4\) and \(v=1\), we choose

\begin{equation}
U=c_E=c_M=\eta=\lambda=\tau,
\qquad
\xi_{\rm DD}=-\tau,
\qquad
0\le\tau\le0.75.
\end{equation}

Along this path, \(\tau\) simultaneously labels changes in the additional-field kinetic terms, potential and curvature coupling. At \(\tau=0\) these terms vanish together, and the static metric--scalar equations reduce to the Einstein--Klein--Gordon system, providing the GR reference for nonzero-coupling configurations.

Along this parameter path, on a purely magnetic background with the unit vector aligned with the local time direction, the reduced local principal part has positive-definite kinetic and spatial-gradient matrices \(K\) and \(G\) when \(b^2\le1\) and \(0<\tau<\tfrac{\sqrt{145}-9}{4}\). This domain covers the nonzero parameters used here. The reduction and derivation of the positivity domain are given in appendix~\ref{sec:principal_part}.

Setting \(a_\infty=1\) fixes the time normalization. The asymptotic parameters are then

\begin{equation}
\alpha=1-\frac\tau4,\qquad
N_\infty=\alpha^{-1},\qquad
\ell_{\rm cone}=\alpha-1=-\frac\tau4.
\end{equation}

With \(n=\alpha N\) and \(\sigma=a/\sqrt n\), the metric becomes

\begin{equation}
ds^2=-n\sigma^2dt^2+\alpha\,\frac{dr^2}{n}+r^2d\Omega^2,
\qquad
n_\infty=\sigma_\infty=1.
\label{eq:normalized_conical_metric}
\end{equation}

At large radius, \(a\to1\) and \(N\to\alpha^{-1}\). Introducing the radial coordinate \(\rho=\sqrt{\alpha}\,r\), the leading-order metric takes the form

\begin{equation}
ds^2\simeq-dt^2+d\rho^2
+\frac{\rho^2}{\alpha}
\left(d\theta^2+\sin^2\theta\,d\varphi^2\right).
\label{eq:asymptotic_conical_metric}
\end{equation}

At \(\tau=0\), \(\alpha=1\) and this expression reduces to the Minkowski metric. For \(\tau>0\), \(\alpha=1-\tau/4<1\), and the ratio of the area of a large sphere to the squared radial proper distance approaches \(4\pi/\alpha>4\pi\), giving a solid-angle surplus. As \(\tau\) increases, \(\alpha\) decreases and the surplus grows.

\subsection{Radial equations and boundary conditions}
\label{sec:radial_equations}

We substitute the static ansatz into the action, perform the angular integration, and factor out the common contribution \(4\pi\). Using the definition of the double-dual curvature tensor, the curvature-coupling contribution to the radial density can be written, after integration by parts, as
\begin{equation}
\begin{aligned}
\frac{\xi_{\rm DD}}4\frac{ar^2}{\sqrt N}
L_{\mu\nu\rho\sigma}B^{\mu\nu}B^{\rho\sigma}
&=-\xi_{\rm DD}r^2b^2(\sqrt N\,a')'\\
&=2\xi_{\rm DD}\sqrt N\,r b(b+rb')a'
-\left(\xi_{\rm DD}r^2b^2\sqrt N\,a'\right)'.
\end{aligned}
\label{eq:dd_radial_reduction}
\end{equation}
The final term is a radial total derivative; removing it yields the metric--magnetic cross term in the complete radial density. Setting \(\xi_{\rm DD}=-\tau\) and \(\mu=1\), and removing the remaining fixed radial boundary terms, gives the complete radial Lagrangian density

\begin{equation}
\begin{aligned}
L_{\rm stat}={}&
\frac{4a(1+N)}{\sqrt N}
+8r\sqrt N\,a'
-2\tau\sqrt N\,r b(b+rb')a'\\
&+\frac{ar^2}{\sqrt N}\left[
\frac{\tau N}{2}\left(\frac{a'}a\right)^2
-\frac{\tau N}{2}\left(b'^2+\frac{2b^2}{r^2}\right)\right.\\
&\left.\hspace{2em}
-\frac\tau4(b^2-1)^2
+\left(\frac{\omega^2}{a^2}-1\right)\psi^2
-N\psi'^2
\right].
\end{aligned}
\end{equation}

The radial field equations follow by varying \(L_{\rm stat}\) with respect to \(a,N,b,\psi\). To express them, we define

\begin{equation}
\begin{aligned}
A&=\frac{a'}a,\qquad q=\frac\omega a,\\
V_b&=\frac\tau4(b^2-1)^2,\qquad
F=8r-2\tau r b(b+rb').
\end{aligned}
\end{equation}

Here \(A\) is the logarithmic redshift gradient, \(q(r)\) is the scalar frequency measured by local static observers, and \(V_b\) is the magnetic potential term. The coordinate frequency \(\omega\) is constant, whereas the local frequency \(q\) varies with the metric function \(a\).

The metric equation obtained by varying \(a\) can be written in flux form,

\begin{equation}
\begin{aligned}
\left[\sqrt N\left(F+\tau r^2A\right)\right]'={}&
\frac{4(1+N)}{\sqrt N}
-\frac\tau2 r^2\sqrt N\,A^2\\
&-\frac\tau2 r^2\sqrt N
\left(b'^2+\frac{2b^2}{r^2}\right)\\
&-\frac{r^2}{\sqrt N}
\left[V_b+(q^2+1)\psi^2+N\psi'^2\right].
\end{aligned}
\label{eq:static_metric_flux}
\end{equation}

Because \(L_{\rm stat}\) does not contain \(N'\), variation with respect to \(N\) gives the radial constraint,

\begin{equation}
\begin{aligned}
\mathcal C\equiv{}&
4(N-1)+NAF
+\frac\tau2Nr^2(A^2-b'^2)-\tau Nb^2\\
&+r^2\left[V_b+(1-q^2)\psi^2\right]
-Nr^2\psi'^2=0.
\end{aligned}
\end{equation}

Variation of the magnetic and scalar amplitudes gives two further radial equations. For \(\tau>0\), dividing the magnetic equation by the common factor \(\tau\) yields

\begin{equation}
\begin{aligned}
b''&+\left(\frac2r+A+\frac{N'}{2N}\right)b'\\
&+\left(\frac{2a''}a+\frac{AN'}N-\frac{2}{r^2}\right)b
-\frac{b(b^2-1)}N=0.
\end{aligned}
\end{equation}

The scalar amplitude satisfies

\begin{equation}
\begin{aligned}
\psi''&+\left(\frac2r+\frac{a'}a+\frac{N'}{2N}\right)\psi'
+\frac{q^2-1}{N}\psi=0.
\end{aligned}
\label{eq:static_scalar}
\end{equation}

For the static spherical ansatz, \(W_{\lambda\alpha}=0\), \(E_\alpha=0\), \(M^2=b^2\) and \(Z_{\lambda\alpha}Z^{\lambda\alpha}=N(b'^2+2b^2/r^2)\). Contracting the unit-vector equation with \(u^\rho\) and using the identity \(u^\rho\Box u_\rho=-\nabla_\lambda u_\rho\nabla^\lambda u^\rho\) implied by the unit norm gives the constraint multiplier,

\begin{equation}
\begin{aligned}
\Lambda(r)=\frac12\left[
UN A^2
-c_MN\left(b'^2+\frac{2b^2}{r^2}\right)
-\lambda(b^2-v^2)b^2
\right].
\end{aligned}
\end{equation}

Thus \(\Lambda(r)\) is determined by the metric, magnetic amplitude and their radial derivatives. The spatial components of the vector equation vanish identically for this static ansatz.

At \(\tau=0\), the metric equation and radial constraint reduce to

\begin{equation}
\begin{aligned}
rN'&=1-N-\frac{r^2}{4}
\left[N\psi'^2+(q^2+1)\psi^2\right],\\
\frac{a'}a&=\frac{1-N}{2rN}
+\frac{r}{8N}
\left[N\psi'^2+(q^2-1)\psi^2\right].
\end{aligned}
\label{eq:gr_static}
\end{equation}

Together with the scalar equation, these form the Einstein--Klein--Gordon system in our normalization.

Combined with smoothness at the center, the radial equations give the near-center expansion

\begin{equation}
\begin{aligned}
N&=1+O(r^2),\qquad a=a_0+O(r^2),\\
b&=b_1r+O(r^3),\\
\psi&=\psi_0+\frac{1-q_0^2}{6}\psi_0r^2+O(r^4).
\end{aligned}
\end{equation}

Here \(a_0\) and \(\psi_0\) are the central metric function and scalar amplitude, respectively, \(b_1\) is the central slope of the magnetic amplitude, and \(q_0=\omega/a_0\). The first derivatives of the metric functions and scalar amplitude vanish at the center. The magnetic amplitude starts linearly, ensuring that the two-form is smooth at the origin. The quadratic scalar term is determined jointly by its central amplitude and local frequency.

At large radius, we fix the time normalization by \(a\to1\) and require \(N\to N_\infty\), magnetic amplitude \(b\to1\) and scalar amplitude \(\psi\to0\), so the configuration approaches the selected vacuum. The metric and magnetic amplitude then have the asymptotic expansions

\begin{equation}
\begin{aligned}
a&=1-\frac hr+O(r^{-2}),\\
N&=N_\infty\left(1-\frac{2h}{r}\right)+O(r^{-2}),\\
b&=1-\frac{N_\infty}{r^2}+O(r^{-4}).
\end{aligned}
\end{equation}

\begingroup\sloppy
Here \(h\) is the integration constant controlling the \(1/r\) correction to the asymptotic metric. At leading order, the scalar tail has exponential decay rate \(\sqrt{(1-\omega^2)/N_\infty}\), so exponential decay requires \(|\omega|<1\).
\par\endgroup

On the selected branches, specifying \(\tau\) and the central scalar amplitude \(\psi_0\) fixes the central local frequency \(q_0\) and, for nonzero \(\tau\), the central magnetic slope \(b_1\) through the scalar-decay and magnetic-vacuum conditions. Setting \(a_\infty=1\) fixes the time normalization, and the scalar frequency is \(\omega=a_0q_0\). The asymptotic coefficient \(h\) is extracted from the resulting solution.

\subsection{Physical quantities and comparison criteria}
\label{sec:physical_quantities}

For nonzero \(\tau\), the asymptotic geometry has a solid-angle surplus and does not satisfy the asymptotic-flatness condition required by the standard ADM mass prescription. The dynamics and nonminimal curvature couplings of the unit vector and KR field must also enter the boundary variation of the energy. The usual Komar expression therefore does not directly provide the complete conserved energy of this theory. We use Wald's Hamiltonian method to determine the total energy associated with time translations from the boundary variation of the full action\cite{IyerWald1994,Foster2006NoetherCharges}.

We evaluate the mass variation at fixed couplings, keeping the asymptotic time normalization \(a_\infty=1\). For the time-translation generator \(\xi=\partial_t\), the Hamiltonian variation is

\begin{equation}
\delta H_\xi
=\lim_{R\to\infty}\int_{S_R}
\left[\delta\boldsymbol Q_\xi-\iota_\xi\boldsymbol\Theta(\Phi,\delta\Phi)\right],
\qquad \delta\xi=0.
\end{equation}

Here \(\Phi\) denotes all dynamical fields, \(\boldsymbol Q_\xi\) is the Noether-charge two-form associated with the generator \(\xi\), and \(\boldsymbol\Theta\) is the symplectic-potential three-form. The minimally coupled complex scalar makes no direct contribution to the Noether-charge two-form, but its variation enters the symplectic potential. Exponential decay of the scalar and its radial derivative makes this surface contribution vanish at infinity.

Subleading variations of the two-form and higher-order metric corrections likewise do not contribute to the final asymptotic constant term. Substituting the selected asymptotic expansions into the boundary integral gives

\begin{equation}
\delta\hat E=4\pi\sqrt{N_\infty}(8-3\tau)\,\delta h.
\end{equation}

Here \(\hat E=\mu E/\Phi_*^2\) is the dimensionless conserved energy of the numerical action, and the field-scale definition implies \(G_{\rm bare}\Phi_*^2=1/(32\pi)\). The boundary calculation is detailed in appendix~\ref{sec:wald_surface}. Within each family at fixed \(\tau\), we fix the additive energy constant by setting \(\hat E=0\) at \(h=0\), giving

\begin{equation}
\hat E=4\pi\sqrt{N_\infty}(8-3\tau)h,\qquad
\hat M_W=G_{\rm bare}\mu E=\frac{\hat E}{32\pi}.
\label{eq:wald_energy_mass}
\end{equation}

Here \(\hat M_W\) is the dimensionless Wald mass normalized with the bare gravitational constant. In our areal-radius coordinate, the standard Misner--Sharp geometric mass is \(m_{\rm MS}=r(1-N)/2\)\cite{Hayward1996SphericalEnergy}. The asymptotic pure-cone geometry \(N=\alpha^{-1}\) contributes the linear background term \(m_{{\rm MS},{\rm cone}}=(1-\alpha^{-1})r/2\). Subtracting this term and applying the normalization factor \(\alpha^{3/2}\), we define the geometric mass function

\begin{equation}
\begin{aligned}
m_{\rm geom}(r)
&=\alpha^{3/2}\left[m_{\rm MS}(r)-m_{{\rm MS},{\rm cone}}(r)\right]\\
&=\frac{\sqrt{\alpha}\,r}{2}[1-\alpha N(r)].
\end{aligned}
\label{eq:geometric_mass}
\end{equation}

In the radial coordinate \(\rho=\sqrt{\alpha}\,r\), the asymptotic metric function is \(n=1-2m_{{\rm geom},\infty}/\rho+O(\rho^{-2})\), where \(m_{{\rm geom},\infty}=\sqrt{\alpha}\,h\); the areal radius of the spheres remains \(r\). At the GR endpoint \(\alpha=1\), \(m_{\rm geom}\) reduces to the standard Misner--Sharp geometric mass.

The Wald-energy expression gives the asymptotic relation between geometric mass and conserved total energy,

\begin{equation}
\hat M_W=\frac{8-3\tau}{8-2\tau}\,m_{{\rm geom},\infty}.
\end{equation}

This conversion applies to asymptotic totals. In the numerical results, \(\hat M_W(R)\) is a Wald-mass estimate obtained by combining finite-boundary data with the asymptotic expansion.

The scalar tail extends to large radius, so a boson star has no sharply defined surface. We characterize its size by the 99\% geometric radius \(R_{{\rm geom},99}\), at which \(m_{\rm geom}(r)\) reaches 99\% of its finite-boundary value. The corresponding geometric mass and compactness are defined by

\begin{equation}
\begin{aligned}
M_{{\rm geom},99}
&=0.99m_{\rm geom}(R_{\rm out}),\\
m_{\rm geom}(R_{{\rm geom},99})
&=M_{{\rm geom},99},\\
C_{{\rm geom},99}
&=\frac{M_{{\rm geom},99}}{R_{{\rm geom},99}}.
\end{aligned}
\label{eq:geometric_radius_compactness}
\end{equation}

The radius is extracted from a piecewise Hermite representation of the geometric mass function and checked against a piecewise linear representation. Changes in the outer geometric mass also move the percentage target, so the radius and compactness are separately checked under changes of outer domain and mesh.

The dimensionless complex-scalar action is invariant under the global phase transformation \(\phi\to e^{-i\chi}\phi\) and therefore admits a conserved current. Choosing positive charge for positive frequency, we write

\begin{equation}
\begin{aligned}
j^\mu
&=-i\left(
\bar\phi\nabla^\mu\phi-\phi\nabla^\mu\bar\phi
\right),\\
\nabla_\mu j^\mu&=0,\qquad
j^t=\frac{2\omega\psi^2}{a^2}.
\end{aligned}
\end{equation}

With the future-directed unit normal \(n_\mu=(-a,0,0,0)\) to a time slice, the positive charge is defined as \(Q_R=-\int n_\mu j^\mu d\Sigma\). Between the numerical inner boundary \(r_0\) and outer boundary \(R\), it is

\begin{equation}
Q_R=8\pi\int_{r_0}^R\frac{q(r)\,r^2\psi(r)^2}{\sqrt{N(r)}}\,dr.
\label{eq:scalar_charge}
\end{equation}

The finite-domain estimate of the physical boson number is \(N_{B,R}=(\Phi_*^2/\mu^2)Q_R\), so \(Q_R\) is the normalized charge of the numerical action. In the same normalization as the Wald mass, the total boson rest mass satisfies \(G_{\rm bare}\mu(\mu N_{B,R})=Q_R/(32\pi)\). Writing \(\bar Q_R=Q_R/(32\pi)\), the energy--charge difference is

\begin{equation}
\mathcal B_R=\hat M_W(R)-\bar Q_R.
\end{equation}

At the GR endpoint, \(\mathcal B_R\) is the finite-interval estimate of the usual binding energy in this normalization. For nonzero \(\tau\), the regular scalar-free KR background itself carries energy, so \(\mathcal B_R\) also includes a background contribution. We independently solve for the regular \(\psi=0\) background at the same couplings, in the same magnetic-vacuum sector and with the time normalization \(a_\infty=1\). Relative to this background, we define the relative binding energy and the energy difference normalized by the total boson rest mass,

\begin{equation}
\begin{aligned}
\mathcal B_{\rm rel}(R,R_{\rm bg})
 &=\hat M_{W,\star}(R)-\hat M_{W,{\rm bg}}(R_{\rm bg})-\bar Q_R,\\
\varepsilon_b&=\frac{32\pi\mathcal B_{\rm rel}}{Q_R}.
\end{aligned}
\label{eq:relative_binding}
\end{equation}

Here \(R\) and \(R_{\rm bg}\) are the finite outer boundaries of the star and background, respectively. Both masses use the same Wald normalization and the same order of asymptotic expansion. A common shift of their energy zero leaves \(\mathcal B_{\rm rel}\) unchanged.

\section{Numerical method and static structure}
\label{sec:static_results}

\subsection{Numerical method and comparison conditions}
\label{sec:numerical_method}
To construct static, spherically symmetric nodeless equilibria, we solved eqs.~\eqref{eq:static_metric_flux}--\eqref{eq:static_scalar} with the regular-center and far-field conditions of section~\ref{sec:radial_equations}. At the GR endpoint, we used eqs.~\eqref{eq:static_scalar} and \eqref{eq:gr_static}. We discretized the equations in the logarithmic radial coordinate \(x=\log r\) using the Hermite--Simpson scheme and solved the resulting nonlinear algebraic system by Newton iteration. The threshold for the unweighted discrete residual was \(10^{-11}\). The numerical variables are

\begin{equation}
\left(b,\ z,\ x_a,\ N,\ \log\psi,\ k,\ q\right),
\label{eq:numerical_state_variables}
\end{equation}

where

\begin{equation}
z=rb',\qquad x_a=\frac{ra'}{a},\qquad k=\frac{r\psi'}{\psi}.
\label{eq:radial_auxiliary_variables}
\end{equation}

The logarithmic scalar representation tracks relative changes in the decaying tail of positive-amplitude configurations. At fixed path parameter \(\tau\), we used the central scalar amplitude \(\psi_0\) as the continuation parameter. Each converged configuration provided the initial guess for a neighboring one\cite{ReidChoptuik2016DefectStatic}, allowing us to follow the equilibrium curve through frequency turns.

We solved the equations on the finite radial interval \(r_0\le r\le R\), with inner and outer boundary conditions obtained from the regular-center and far-field asymptotic expansions, respectively. The baseline branches used \(r_0=10^{-5}\) and \(R=64\), with larger outer domains for broader configurations. Geometric radii and compactnesses were extracted from refined profiles that passed outer-domain and mesh-refinement checks. The stellar configurations in figure~\ref{fig:1} and table~\ref{tab:representative_structures}, and those near the local merger in table~\ref{tab:critical_merger}, used \(R_{\rm out}=768\) and 4608 radial intervals.

For the baseline branches and the regular fixed-frequency structure and energy samples, the finite-wall magnetic and scalar approximations are, respectively,

\begin{equation}
\begin{aligned}
z+\frac{2\beta_b}{R^2}+\sqrt{\frac{2}{N_\infty}}\,R\left(b-1-\frac{\beta_b}{R^2}\right)&=0,\\
k+R\sqrt{\frac{1-q^2}{N}}+1+\frac{x_a}{2(1-q^2)}&=0,
\end{aligned}
\end{equation}

where \(\beta_b=-N_\infty\), and the scalar condition requires \(q^2<1\) at the outer boundary. The magnetic condition retains the \(r^{-2}\) forced tail, with the approximate homogeneous decay rate \(\kappa_0^2=2/N_\infty\).

In the exterior decay region \(q^2<1\), the local WKB approximation through first-order amplitude transport gives the decaying scalar solution
\begin{equation}
\psi(r)\propto
\frac{\exp\!\left[-\displaystyle\int^r
\sqrt{\frac{1-q^2(s)}{N(s)}}\,ds\right]}
{r\,a^{1/2}(r)[1-q^2(r)]^{1/4}}.
\label{eq:scalar_wkb_tail}
\end{equation}
Taking its logarithmic derivative and using \(q'=-qa'/a\) gives
\begin{equation}
k=\frac{r\psi'}{\psi}
\simeq
-r\sqrt{\frac{1-q^2}{N}}
-1-\frac{x_a}{2(1-q^2)}.
\label{eq:scalar_wkb_log_derivative}
\end{equation}
At \(r=R\) this reproduces the scalar boundary condition above. The constant \(1\) comes from the spherical \(1/r\) factor, and the final term is the amplitude-transport correction.

The local-merger and frequency-response calculations instead use a coupled magnetic boundary condition including the fourth-order forced tail,

\begin{equation}
\begin{aligned}
z-z_{\rm tail}+\kappa_mR(b-b_{\rm tail})&=0,\\
b_{\rm tail}&=1+\frac{\beta_b}{R^2}+\frac{b_4(h_1,\tau)}{R^4},\\
z_{\rm tail}&=-\frac{2\beta_b}{R^2}-\frac{4b_4(h_1,\tau)}{R^4},\\
\kappa_m^2&=\frac{(4-\tau)(8-3\tau)}{2(8-7\tau)}.
\end{aligned}
\label{eq:coupled_magnetic_boundary}
\end{equation}

Here \(h_1\) is the finite-tail estimate defined in appendix~\ref{sec:finite_tail}, which also gives the fourth-order coefficient \(b_4(h_1,\tau)\). The outer-domain and mesh comparisons for the local-merger analysis, together with the linear frequency-response calculation for the critical candidate in table~\ref{tab:critical_merger}, all used this coupled prescription.

To compare configurations with a common asymptotic time normalization, we estimate the finite-boundary clock factor from the second-order asymptotic expansion and use it to determine the frequency. For the formal tail at \(a_\infty=1\),

\begin{equation}
\begin{aligned}
a(r)&=1-\frac hr+\frac{A_2(h,\tau)}{r^2}+O(r^{-3}),\\
N(r)&=N_\infty\left(1-\frac{2h}{r}\right)
+\frac{N_2(h,\tau)}{r^2}+O(r^{-3}).
\end{aligned}
\end{equation}

The asymptotic coefficients \(A_2\) and \(N_2\) are determined by the far-field equations. The finite-boundary clock factor and frequency are then

\begin{equation}
\mathcal A_R=1-\frac{h_1}{R}+\frac{A_2(h_1,\tau)}{R^2},\qquad
\omega_{\rm ft}=q(R)\mathcal A_R.
\label{eq:finite_tail_frequency}
\end{equation}

Here \(h_1\) estimates the asymptotic parameter \(h\) from finite-boundary data, and \(\mathcal A_R\) is the finite-order approximation to \(a(R)\) in this time normalization. The prescription for \(h_1\) is given in appendix~\ref{sec:finite_tail}. Its sensitivity to the outer domain and truncation is checked together with the other physical quantities.

We constructed equilibrium branches for five representative path parameters, \(\tau=0,0.15,0.30,0.45,0.60\), with \(\tau=0\) giving the GR static configurations. If the observed signal is identified with the model's asymptotic radial tensor mode, photons are minimally coupled, and the action is valid in the relevant frequency band, the GW170817 speed constraint\cite{AbbottEtAl2017GW170817GRB} gives \(\tau\lesssim2\times10^{-15}\). The nonzero values used here are therefore illustrative theoretical parameters, chosen to make Lorentz-breaking structural differences visible and to explore their effects on boson-star properties.

With a common asymptotic time normalization, we fix the scalar frequency and examine structural changes along the parameter path. Frequency turns allow several equilibria to share the same frequency. For these comparisons, we consistently select the lower-central-amplitude branch before the first low-frequency turn, hereafter the weak branch. Each configuration directly satisfies the target-frequency condition

\begin{equation}
q(R)\mathcal A_R=\omega_{\rm target}.
\label{eq:fixed_finite_tail_frequency}
\end{equation}

The fixed-frequency comparisons of mass, scalar charge, geometric compactness and relative binding energy use the common frequencies 0.80, 0.85, 0.90, 0.95 and 0.99. We extend the same parameter path to \(\tau=0.75\), taking

\begin{equation}
\tau_j=\frac{3j}{80},\qquad j=0,\ldots,20.
\label{eq:common_frequency_parameter_grid}
\end{equation}

The lines between nodes in figures~\ref{fig:2}(b), \ref{fig:3}(b), \ref{fig:4} and \ref{fig:6}--\ref{fig:8} use local shape-preserving interpolation solely for display. Branch curves retain the continuation order in central amplitude.

We assessed numerical accuracy by enlarging the outer domain, refining the radial mesh and evaluating independent field-equation residuals\cite{ReidChoptuik2016DefectStatic,ShampineMuirXu2006Bvp}. In the outer-domain comparisons, the relative changes in the 99\% geometric radius and geometric compactness were below \(0.2\%\) for all sampled branch configurations. Independent field-equation checks for representative fixed-frequency configurations covered every radial node, including the outermost one. The thresholds were \(2\times10^{-4}\) for the Euler--Lagrange and relative Klein--Gordon residuals, and \(10^{-5}\) for the derivative-definition and radial-constraint residuals. All evaluated residuals met their corresponding thresholds.

\subsection{Field profiles and global quantities at fixed frequency}
\label{sec:field_profiles}

\begin{figure}[htbp]\centering
\includegraphics[width=\linewidth]{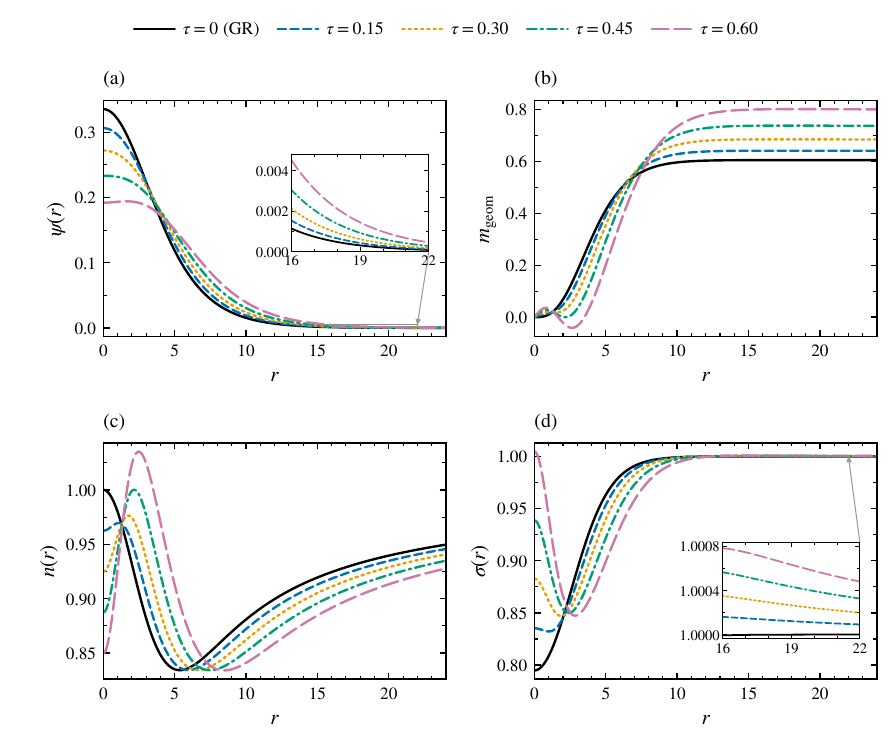}
\caption{Scalar amplitude, geometric mass function and metric functions for different path parameters at the common finite-tail frequency \(\omega_{\rm ft}=0.90\), with \(n=\alpha N\) and \(\sigma=a/\sqrt n\). Insets in (a) and (d) resolve the outer scalar tail and the region where \(\sigma\) approaches unity, respectively.}\label{fig:1}
\end{figure}

For the five weak-branch configurations at the common frequency \(\omega_{\rm ft}=0.90\), the central scalar amplitude decreased with increasing path parameter \(\tau\), while the scalar profile extended to larger radii, as shown in figure~\ref{fig:1}(a). At \(\tau=0.6\), the maximum occurred at nonzero radius and the center became a local minimum. All profiles remained nodeless, so the off-center peak reflected a radial redistribution within the same class of nodeless configurations. Similar nonmonotonic bosonic profiles also occur in nonminimally coupled boson-star--global-monopole systems\cite{MarunovicMurkovic2014DefectBosonStar}.

Off-center peaks also appeared at the sampled high-frequency end for larger path parameters, even though the central scalar amplitude was already small.

The geometric mass function computed from the numerical \(N(r)\) using eq.~\eqref{eq:geometric_mass} became nonmonotonic in the core for larger parameters. The radial metric function \(n(r)\) showed corresponding variations, as illustrated in figure~\ref{fig:1}.

The charge integral depends jointly on the full radial profile, local frequency and proper volume element. A lower central amplitude can therefore coexist with a larger total scalar charge.

\begin{table}[tp]\centering\small

\renewcommand{\arraystretch}{1.22}
\begin{tabularx}{\textwidth}{@{}*{6}{>{\centering\arraybackslash}X}@{}}\toprule
\(\tau\) & \(\psi_0\) & \(\hat M_W(R)\) & \(Q_R\) & \(q_0\) & \(\hat M_{W,{\rm bg}}\) \\
\midrule
0.00 & 0.335471 & 0.604616 & 62.4211 & 1.132149 & 0.00000 \\
0.15 & 0.306325 & 0.626990 & 67.7072 & 1.098238 & -0.03084 \\
0.30 & 0.272043 & 0.654237 & 73.7767 & 1.060164 & -0.06454 \\
0.45 & 0.233356 & 0.686991 & 80.7490 & 1.017916 & -0.10159 \\
0.60 & 0.192051 & 0.725365 & 88.7010 & 0.971812 & -0.14261 \\
\bottomrule\end{tabularx}\caption{Representative stellar configurations at the common frequency \(\omega_{\rm ft}=0.90\), together with their regular scalar-free background masses \(\widehat M_{W,\rm bg}\) at the same parameters; \(q_0\) is the central local frequency.}\label{tab:representative_structures}
\end{table}

The metric functions in figures~\ref{fig:1}(c) and (d) determine the local frequency \(q=\omega/a\) through \(a=\sigma\sqrt n\). To relate this change to the scalar profile, we write the scalar's local energy density and radial pressure as

\begin{equation}
\rho_\phi=N\psi'^2+(q^2+1)\psi^2,\qquad
P_{r,\phi}=N\psi'^2+(q^2-1)\psi^2.
\label{eq:scalar_density_pressure}
\end{equation}

Regularity requires the scalar gradient to vanish at the center, giving \(P_{r,\phi}(0)=(q_0^2-1)\psi_0^2\). The central expansion also gives \(\psi''(0)=(1-q_0^2)\psi_0/3\). The values in table~\ref{tab:representative_structures} show that \(q_0\) decreased with increasing path parameter and was below unity at \(\tau=0.6\). This accounts for both the negative central radial pressure and the outward increase in scalar amplitude near the origin, consistent with the central minimum in figure~\ref{fig:1}(a).

The near-center gravitational response is characterized by the quadratic temporal-metric coefficient \(a_2\). Expanding the temporal metric function as \(a(r)=a_0[1+a_2r^2+O(r^4)]\), the central field equations along the selected coupling path give

\begin{equation}
a_2=\frac{(8q_0^2-4)\psi_0^2-12\tau b_1^2-\tau}{12(8-\tau)}.
\label{eq:central_lapse_coefficient}
\end{equation}

Here the KR gradient--curvature combination \(-12\tau b_1^2\) and magnetic potential term \(-\tau\) both lower the central metric coefficient \(a_2\). For a neutral probe instantaneously at rest, the initial radial acceleration with respect to proper time is \(\ddot r=-Na'/a\simeq-2a_2r\). The negative \(a_2\) in the selected \(\tau=0.6\) configuration therefore gives an outward initial acceleration near the center, corresponding to a locally repulsive gravitational response. The GR reference configuration gives an inward acceleration in the same region.

\subsection{Branch structure of mass and charge}
\label{sec:mass_charge_branches}

\begin{figure}[tp]\centering
\includegraphics[width=\linewidth]{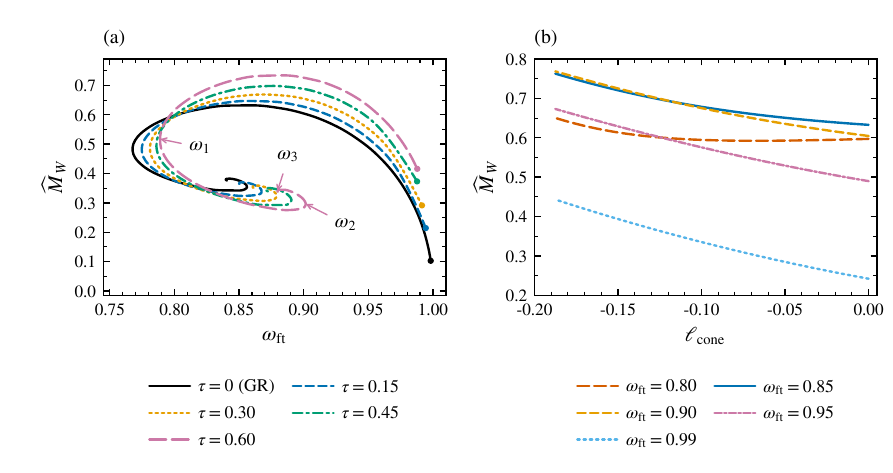}
\caption{Finite-domain Wald-mass estimates for five path parameters. The left panel connects numerical solutions in central-amplitude continuation order and marks the first three frequency turns \(\omega_1,\omega_2,\omega_3\) on the \(\tau=0.60\) curve. The right panel compares the selected weak branches at five common finite-tail frequencies.}\label{fig:2}
\end{figure}

For solutions continued in central scalar amplitude, we compute the Wald-mass estimates and scalar charge using eqs.~\eqref{eq:wald_energy_mass} and \eqref{eq:scalar_charge}, respectively. Branches are characterized by the finite-tail frequency in eq.~\eqref{eq:finite_tail_frequency}. As the central scalar amplitude increased, the Wald mass for each of the five path parameters first rose to a peak and then fell. The frequency continued to decrease before turning, and the mass--frequency curve developed an inward spiral, as shown in figure~\ref{fig:2}(a). Several equilibria with different masses and central amplitudes can therefore share the same frequency. With increasing path parameter, the sampled mass peaks rose and the first three frequency turns shifted to higher frequencies.

In order of increasing central scalar amplitude, we denote the first three frequency turns by \(\omega_1\), \(\omega_2\) and \(\omega_3\). Here \(\omega_1\) and \(\omega_3\) are local frequency minima, while \(\omega_2\) is the intervening maximum. Table \ref{tab:sampled_turns} lists the sampled mass peaks and turn locations, all estimated from sampled equilibrium configurations.

\begin{table}[htbp]\centering\small

\begin{tabularx}{\textwidth}{@{}*{7}{>{\centering\arraybackslash}X}@{}}\toprule
\(\tau\) & \(\hat M_{W,\rm peak}\) & \(\omega_{\rm peak}\) & \(\psi_{0,\rm peak}\) & \(\omega_1\) & \(\omega_2\) & \(\omega_3\) \\
\midrule
0.00 & 0.63297 & 0.85146 & 0.550 & 0.76762 & 0.85616 & 0.83970 \\
0.15 & 0.64732 & 0.86374 & 0.460 & 0.77468 & 0.86758 & 0.85007 \\
0.30 & 0.66855 & 0.86851 & 0.400 & 0.78106 & 0.87910 & 0.86043 \\
0.45 & 0.69731 & 0.87676 & 0.320 & 0.78604 & 0.89057 & 0.87045 \\
0.60 & 0.73377 & 0.87961 & 0.260 & 0.78883 & 0.90162 & 0.87962 \\
\bottomrule\end{tabularx}\caption{Sampled mass peaks and first three frequency turns. Masses use the second-order-tail Wald estimate; the central-amplitude column corresponds to the mass peak. Turns are ordered by increasing central amplitude.}\label{tab:sampled_turns}
\end{table}

\begin{figure}[tp]\centering
\includegraphics[width=\linewidth]{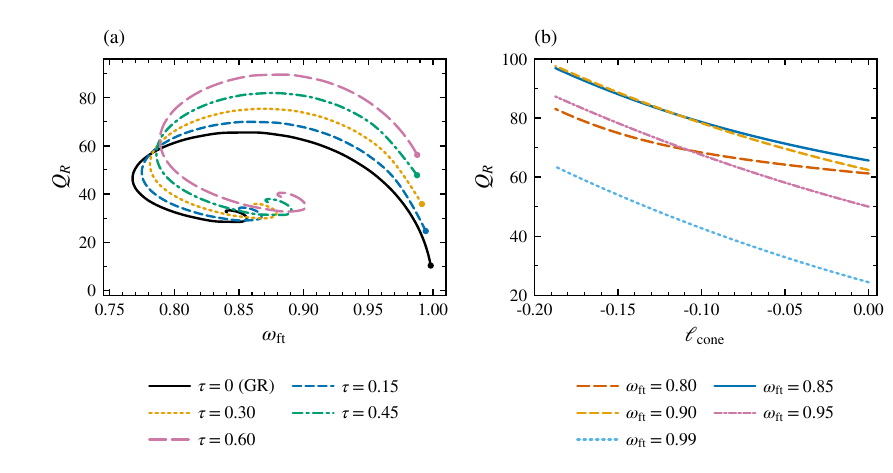}
\caption{Scalar Noether-charge branches (left) and weak-branch parameter comparisons at five common frequencies (right), using the same configurations as in figure~\ref{fig:2}.}\label{fig:3}
\end{figure}

The scalar charge--frequency curves likewise developed turns and inward spirals, with sampled charge peaks increasing along the parameter path, as shown in figure~\ref{fig:3}(a). At fixed frequency, scalar charge increased with the path parameter at all five frequencies, whereas the mass response depended on frequency. The Wald mass first decreased slightly and then rose at \(\omega_{\rm ft}=0.80\), but increased throughout at the other four frequencies (figures~\ref{fig:2}(b) and \ref{fig:3}(b)). Both fixed-frequency panels use \(\ell_{\rm cone}=-\tau/4\) on the horizontal axis, so increasing path parameter corresponds to motion toward negative values.

To examine how the shift of the low-frequency turn affects the range of static configurations available at a given frequency, we fix \(\omega_{\rm ft}=0.78\) and follow two nodeless branches in the low-frequency region. As the path parameter increased, their central amplitudes approached each other and the configurations merged locally at \(\tau_c\simeq0.274\), as shown in table~\ref{tab:critical_merger}.

\begin{table}[tp]\centering\small

\begin{tabularx}{\textwidth}{@{}*{3}{>{\centering\arraybackslash}X}@{}}\toprule
\(\psi_0\) & \(\tau\) & \(d\tau/d\psi_0\) \\
\midrule
1.227343750 & 0.273675959663 & \(2.3896\times10^{-3}\) \\
1.227714086 & 0.273676400759 & \(-5.7594\times10^{-6}\) \\
1.228125000 & 0.273675854368 & \(-2.6515\times10^{-3}\) \\
\bottomrule\end{tabularx}\caption{Representative configurations near the local merger at fixed frequency \(\omega_{\rm ft}=0.78\). The middle row is the critical candidate; \(\mathrm d\tau/\mathrm d\psi_0\) has opposite signs in the rows above and below it.}\label{tab:critical_merger}
\end{table}

This endpoint is associated with the upward shift of the local minimum frequency on the tracked branches. To quantify this shift, we linearized the discrete field equations at fixed central amplitude \(\psi_0\) and calculated the parameter response of the finite-tail frequency. We define

\begin{equation}
\begin{aligned}
\omega_\tau&=\left(\frac{\partial\omega_{\rm ft}}{\partial\tau}\right)_{\psi_0},
\qquad
\omega_{\psi_0}=\left(\frac{\partial\omega_{\rm ft}}{\partial\psi_0}\right)_\tau,\\
d\omega_{\rm ft}&=\omega_\tau\,d\tau+\omega_{\psi_0}\,d\psi_0.
\end{aligned}
\label{eq:frequency_response_identity}
\end{equation}

The redshift and radial-geometry contributions to this response can be separated using the finite-interval Klein--Gordon identity,

\begin{equation}
\begin{aligned}
\omega_{\rm ft}^{\,2}\int_{r_0}^{R}\frac{r^2\psi^2}{a\sqrt N}\,dr
&=\int_{r_0}^{R}\left(a\sqrt N\,r^2\psi'^2
+\frac{ar^2\psi^2}{\sqrt N}\right)dr\\
&\quad-\left[a\sqrt N\,r^2\psi\psi'\right]_{r_0}^{R}.
\end{aligned}
\label{eq:finite_domain_kg_identity}
\end{equation}

Taking its derivative along the same parameter path at fixed \(\psi_0\) and eliminating the scalar-amplitude response with the Klein--Gordon equation yields two geometric contributions grouped by \(\partial_\tau\ln a\) and \(\partial_\tau\ln N\). In the numerical evaluation, we retained finite-endpoint terms and corrections from the residuals of the field equations and linear response, and cross-checked the result against the discrete linear response. For the critical candidate in table~\ref{tab:critical_merger}, \(\omega_\tau\simeq0.0401\), and the redshift and radial-geometry contributions are both positive. Their signs were preserved in the tested outer-domain and mesh comparisons.

The derivative \(\omega_{\psi_0}\) is negative on the lower-central-amplitude side and positive on the higher-amplitude side. As \(\tau\) increases at fixed \(\omega_{\rm ft}\), positive \(\omega_\tau\) therefore requires \(\psi_0\) to increase on the lower-amplitude side and decrease on the higher-amplitude side. Both branches move toward the local frequency minimum. Once the local minimum frequency rises to the prescribed value, adjusting the central amplitude can no longer provide further downward frequency compensation. The two tracked branches then merge and terminate on that fixed-frequency slice.

\subsection{Geometric compactness and the mass--radius relation}
\label{sec:geometric_compactness}

\begin{figure}[tp]\centering
\includegraphics[width=\linewidth]{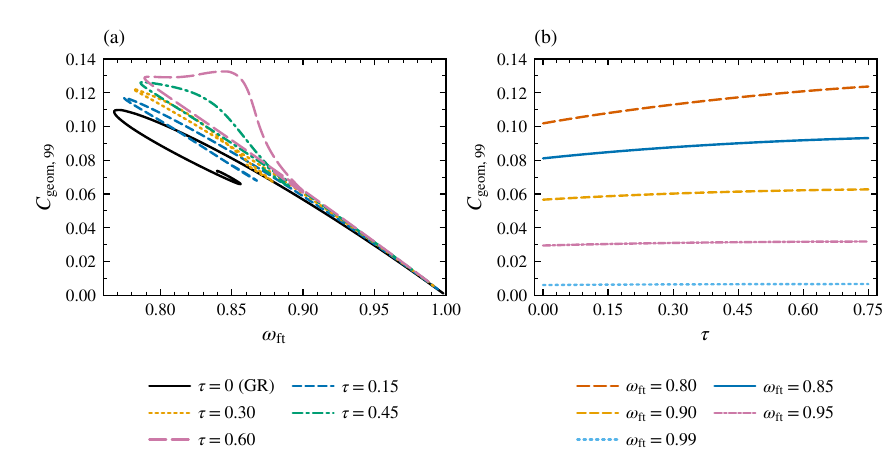}
\caption{Geometric compactness comparisons on finite outer domains. (a) Compactness--frequency branches for five parameters. (b) Compactness versus parameter on the selected weak branches at five common frequencies.}\label{fig:4}
\end{figure}

At the five common frequencies, geometric compactness (defined in eq.~\eqref{eq:geometric_radius_compactness}) on the selected weak branches increased with the path parameter, as shown in figure~\ref{fig:4}. The 99\% geometric radius first decreased and then increased at \(\omega_{\rm ft}=0.80\) and \(0.85\), but increased throughout at the other three frequencies.

\begin{figure}[tp]\centering
\includegraphics[width=0.542328042328\linewidth]{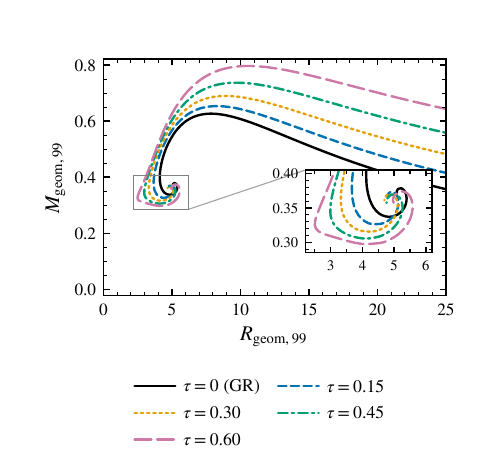}
\caption{Finite geometric mass--radius relation corresponding to figure~\ref{fig:4}(a). The vertical and horizontal axes are \(M_{{\rm geom},99}\) and \(R_{{\rm geom},99}\), respectively. Connecting lines retain the central-amplitude continuation order and inward-turning structure. The main panel uses the common range \(0\le R_{{\rm geom},99}\le25\); the inset enlarges the small-radius inward turns.}\label{fig:5}
\end{figure}

The geometric mass--radius relation for the same configurations is shown in figure~\ref{fig:5}. With increasing path parameter, the sampled geometric mass peaks rose, while continuation in central amplitude generated inward turns at small radii.

Changes in geometric compactness depend on the Wald mass and radius, as well as the conversion between geometric mass and Wald energy. Using the second-order-tail mass estimate, we write

\begin{equation}
\begin{aligned}
C_{{\rm geom},99}
&=0.99\,\mathcal F(\tau)\,
\frac{\hat M_W(R_{\rm out})}{R_{{\rm geom},99}}\,T,\\[4pt]
\mathcal F(\tau)&=\frac{8-2\tau}{8-3\tau},\\[4pt]
T&=\frac{m_{\rm geom}(R_{\rm out})}
{\mathcal F(\tau)\hat M_W(R_{\rm out})}.
\end{aligned}
\label{eq:compactness_factorization}
\end{equation}

\begin{figure}[tp]\centering
\includegraphics[width=\linewidth]{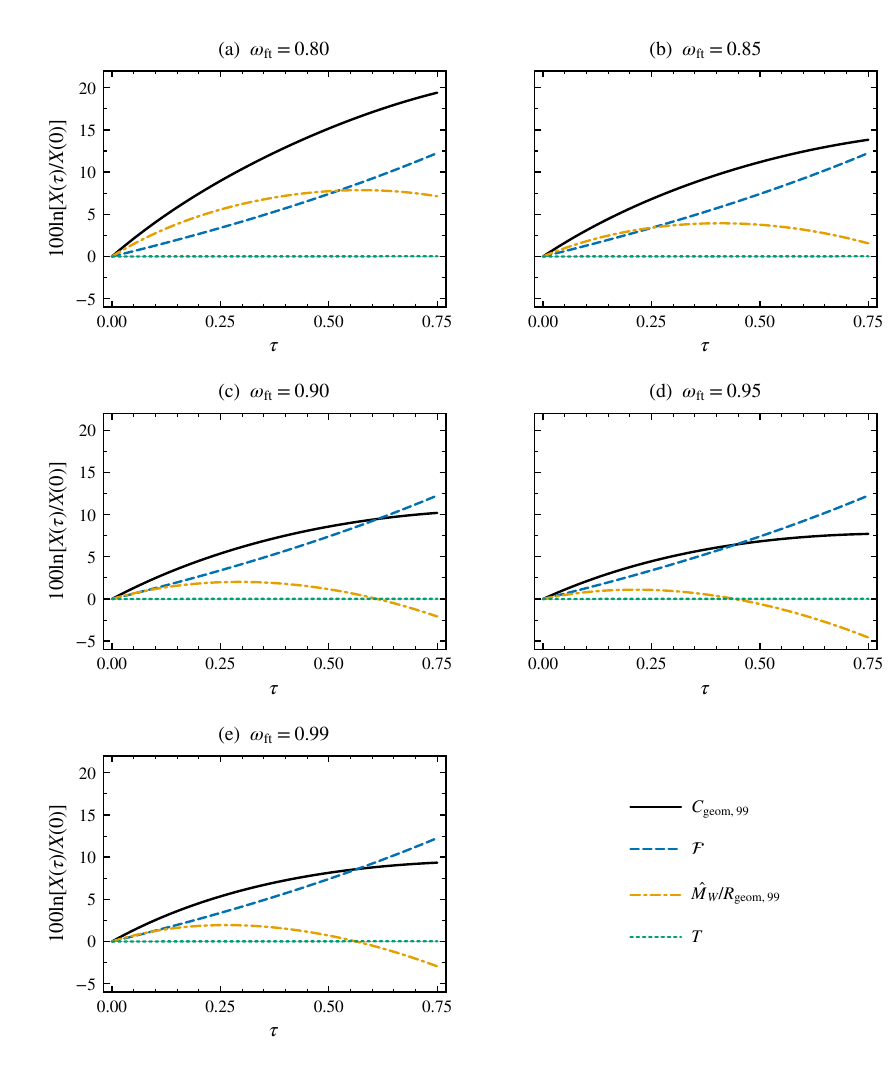}
\caption{Factor decomposition of geometric compactness at five common frequencies. The vertical axis is \(100\ln[X(\tau)/X(0)]\); the four curves in each frequency panel correspond to \(C_{{\rm geom},99}\), the conversion factor \(\mathcal F\), \(\hat M_W/R_{{\rm geom},99}\) and the finite-tail correction \(T\).}\label{fig:6}
\end{figure}

Here \(\mathcal F\) converts between geometric mass and Wald energy, while \(T\) accounts for the difference between the finite-boundary geometric mass and the second-order-tail estimate. The logarithmic change in compactness relative to GR at the same frequency can be separated into contributions from \(\mathcal F\), the ratio of Wald mass to radius and the finite-boundary correction, as shown in figure~\ref{fig:6}.

At \(\omega_{\rm ft}=0.90\), the Wald mass and the 99\% geometric radius increased by similar fractions between the GR endpoint and \(\tau=0.75\), so their contributions to the compactness change largely canceled. Most of the net increase came from the conversion factor \(\mathcal F\), with a smaller contribution from the finite-tail correction. At \(\omega_{\rm ft}=0.99\), the ratio of Wald mass to radius decreased, while geometric compactness still increased.

The additional boundary contribution of a dynamical unit timelike vector to conserved total energy has been calculated explicitly in asymptotically flat Einstein--aether theory\cite{Foster2006NoetherCharges}. In our model, at fixed couplings and asymptotic time normalization, the acceleration kinetic term of the unit timelike vector provides an additional boundary contribution to Wald energy. Along the selected path, a unit of Wald energy corresponds to a larger geometric mass as the parameter increases. Geometric compactness can therefore continue to rise even when the Wald-mass-to-radius ratio falls.

\FloatBarrier
\subsection{Background reference and relative binding energy}
\label{sec:relative_binding}

\begin{figure}[htbp]\centering
\includegraphics[width=\linewidth]{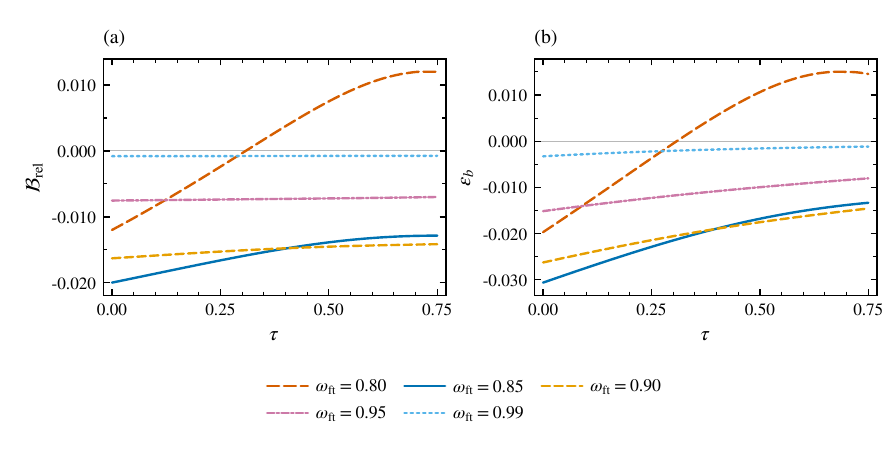}
\caption{Energy comparison at five common frequencies after subtracting the regular background at the same parameters. (a) Relative binding energy \(\mathcal B_{\rm rel}\). (b) Energy difference per unit boson rest mass \(\varepsilon_b\).}\label{fig:7}
\end{figure}

We evaluated relative binding on the selected weak branches at five common frequencies using eq.~\eqref{eq:relative_binding}, with the regular scalar-free background at the same parameters as the reference. Figures \ref{fig:7}(a) and (b) show the relative binding energy \(\mathcal B_{\rm rel}\) and energy difference per unit boson rest mass \(\varepsilon_b\), respectively. Representative background masses are listed in table~\ref{tab:representative_structures}.

\FloatBarrier

At the four higher common frequencies, both energy differences remained negative, placing the stellar energy below that of the regular background plus an equal number of free bosons. As the path parameter increased, the energy difference per unit boson rest mass approached zero, indicating weaker binding relative to this reference state. At \(\omega_{\rm ft}=0.80\), the energy differences crossed from negative to positive before decreasing again at larger path parameters; their positive values place the star above the reference state in energy.

Relative to their respective GR configurations, the \(\tau=0.75\) configurations at all five frequencies had larger 99\% geometric radii and geometric compactnesses, but weaker relative binding. Along our path, the cone parameter \(\ell_{\rm cone}=-\tau/4\) moves in the negative direction as \(\tau\) increases. In the Bumblebee model, moving toward negative \(\ell\) likewise enhances scalar dispersion and weakens energy binding, but decreases compactness\cite{LiuHuangWangYang2026}. In this qualitative comparison of structural trends, both models show radial broadening and weaker energy binding, but their compactnesses respond in opposite directions. Our geometric compactness uses a geometric mass normalized to the conical background, while our relative binding energy subtracts the regular scalar-free background at the same parameters. These definitions differ from those in Ref.~\cite{LiuHuangWangYang2026}.

\begin{figure}[tp]\centering
\includegraphics[width=\linewidth]{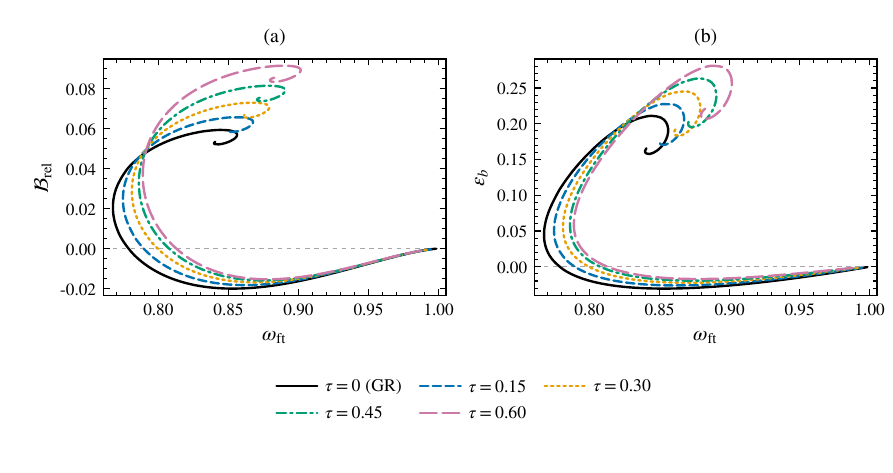}
\caption{Background-relative binding energy along the tracked branches. (a) Relative binding energy \(\mathcal B_{\rm rel}\). (b) Energy difference per unit boson rest mass \(\varepsilon_b\). The reference is the regular scalar-free configuration at the same parameters, and curves connect points in central-amplitude continuation order.}\label{fig:8}
\end{figure}

Following the equilibrium branches in increasing central scalar amplitude at each of the five fixed path parameters, the relative binding energy changed from negative to positive, as shown in figure~\ref{fig:8}. Table \ref{tab:energy_zero} gives the zero-crossing intervals bracketed by neighboring computed configurations. With increasing path parameter, these intervals shifted overall to higher frequencies and lower central amplitudes. The sampled subsequent inward-turning segments retained positive relative binding energy.

\begin{table}[tp]\centering\small

\begin{tabularx}{\textwidth}{@{}*{4}{>{\centering\arraybackslash}X}@{}}\toprule
\(\tau\) & \(\psi_{0,-}\) & \(\psi_{0,+}\) & Frequency bracket for \(\omega_{\rm zero}\) \\
\midrule
0.00 & 1.050 & 1.200 & 0.771466--0.780946 \\
0.15 & 0.950 & 1.000 & 0.786063--0.790173 \\
0.30 & 0.800 & 0.850 & 0.798085--0.803139 \\
0.45 & 0.700 & 0.750 & 0.804092--0.809486 \\
0.60 & 0.600 & 0.650 & 0.807665--0.813528 \\
\bottomrule\end{tabularx}\caption{Intervals bracketing the relative-binding-energy zero on the tracked branches. The central-amplitude endpoints have negative and positive energy differences, respectively, and the last column gives the corresponding frequency interval. Each bracket is formed by neighboring computed configurations.}\label{tab:energy_zero}
\end{table}

The relative binding energies at the two endpoints retained opposite signs in every outer-domain and mesh comparison. Including the variation in reference-background mass, the magnitude of each endpoint energy difference remained larger than the sum of the measured variations. The zero crossing describes a change in energy ordering between the star and its corresponding dissociated state. It is a different branch feature from the local merger of two configurations at fixed frequency 0.78.

\FloatBarrier
\section{From static structure to neutral-probe orbits}
\label{sec:orbits}

\subsection{Geodesic equations and effective potential}
\label{sec:effective_potential}

In this model, the vector and KR fields backreact on the metric, changing the stellar redshift and radial geometry. Lorentz-breaking changes in the structure thus affect radial turning points, precession and the associated approximate gravitational waveforms. In an extreme-mass-ratio inspiral, a stellar-mass compact object can probe the region close to a supermassive central object, making its orbit and radiation useful for studying these geometric effects. We use the five weak-branch configurations at the common finite-tail frequency \(\omega_{\rm ft}=0.90\) in section~\ref{sec:field_profiles} as backgrounds. Their numerical metric functions \(a(r)\) and \(N(r)\) determine the neutral bound orbits compared across path parameters.

We adopt \(M=10^6M_\odot\) and \(m=30M_\odot\) as representative masses for the central boson star and its small companion. The mass ratio is \(m/M=3\times10^{-5}\), allowing the companion's motion to be studied in the test-particle approximation on a fixed boson-star background.

We consider a neutral test particle minimally coupled to the metric, with geodesic motion described by the Lagrangian

\begin{equation}
\mathcal L_{\rm p}
=\frac12 g_{\mu\nu}\dot x^\mu\dot x^\nu.
\end{equation}

Dots denote derivatives with respect to the particle's proper time \(\tau_{\rm p}\). For a massive particle on a timelike geodesic, the four-velocity satisfies \(g_{\mu\nu}\dot x^\mu\dot x^\nu=-1\). Spherical symmetry allows the orbital plane to be chosen as the equatorial plane \(\theta=\pi/2\), giving

\begin{equation}
-a^2\dot t^{\,2}
+\frac{\dot r^{\,2}}{N}
+r^2\dot\varphi^{\,2}
=-1.
\end{equation}

Time-translation and rotational symmetries give the conserved energy and angular momentum per unit mass. With time normalization \(a_\infty=1\), they are

\begin{equation}
E_{\rm ft}=a^2\dot t,
\qquad
L=r^2\dot\varphi.
\end{equation}

Substituting these expressions into the normalization condition gives the radial equation,

\begin{equation}
\dot r^{\,2}
=N\left[
\frac{E_{\rm ft}^{\,2}}{a^2}
-\left(1+\frac{L^2}{r^2}\right)
\right].
\end{equation}

At a radial turning point, \(\dot r=0\), and the corresponding effective potential is

\begin{equation}
V_{\rm eff}(r)
=a(r)\sqrt{1+\frac{L^2}{r^2}}.
\end{equation}

In the static region \(a>0\) and \(N>0\), radial motion is allowed where \(E_{\rm ft}^{\,2}\geq V_{\rm eff}^{\,2}\). For the bound orbits considered here, the two intersections of the energy line with the effective potential determine periapsis and apoapsis. The effective potential sets the accessible radial range, while the factor \(N/a^2\) in the radial equation also affects the rate of motion through that range.

\begin{figure}[tp]\centering
\includegraphics[width=\linewidth]{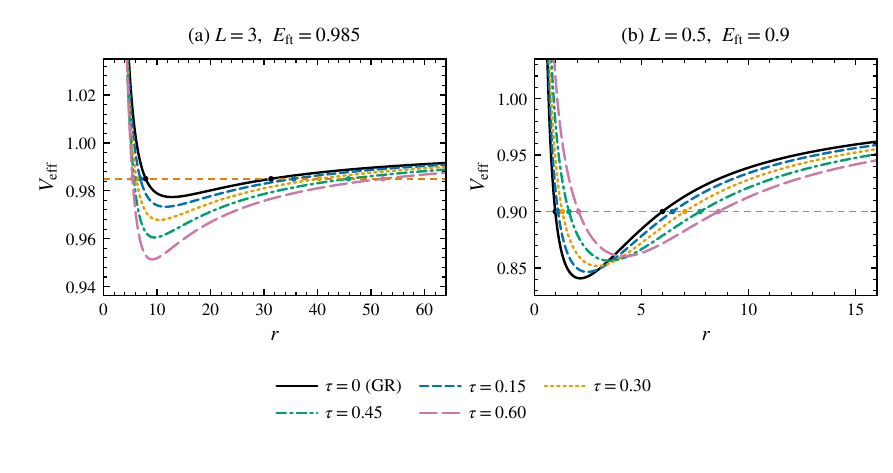}
\caption{Effective potentials for five backgrounds at the common frequency \(\omega_{\rm ft}=0.90\). Exterior grazing and core-penetrating orbits use \((L,E_{\rm ft})=(3,0.985)\) and \((0.5,0.9)\), respectively. Orange dashed lines indicate the probe energies \(E_{\rm ft}\), and dots mark radial turning points.}\label{fig:9}
\end{figure}

We compare exterior grazing and core-penetrating bound orbits in boson-star backgrounds at the same scalar frequency. The angular-momentum term \(L^2/r^2\) creates a centrifugal barrier near the center, becoming stronger as angular momentum increases. At their respective selected energies, exterior grazing orbits encounter a stronger barrier and have periapses at larger radii, whereas core-penetrating orbits have a weaker barrier and reach the central region, as shown in figure~\ref{fig:9}. Across backgrounds with different path parameters, energy and angular momentum are held fixed within each orbit class to isolate the orbital response to changes in background geometry.

\subsection{Orbit integration and accuracy checks}
\label{sec:orbit_integration}

The radial velocity passes through zero and changes sign at periapsis and apoapsis, so taking the square root of the radial energy equation directly requires switching velocity branches at each turning point. We therefore evolve the radial acceleration equation so that the equations of motion describe the turning process continuously. Writing the radial velocity as \(v_r=\dot r\), the first-order system is

\begin{equation}
\begin{aligned}
\dot r&=v_r,\\[2pt]
\dot v_r
&=-\frac{Na'E_{\rm ft}^{\,2}}{a^3}
+\frac{N'}{2N}v_r^{\,2}
+\frac{NL^2}{r^3},\\[2pt]
\dot\varphi&=\frac{L}{r^2},\\[2pt]
\dot t&=\frac{E_{\rm ft}}{a^2}.
\end{aligned}
\label{eq:geodesic_system}
\end{equation}

We solved this system with the fourth-order Runge--Kutta (RK4) method. Each orbit started at periapsis in its respective background, with a common initial azimuth.

\begin{figure}[tp]\centering
\includegraphics[width=\linewidth]{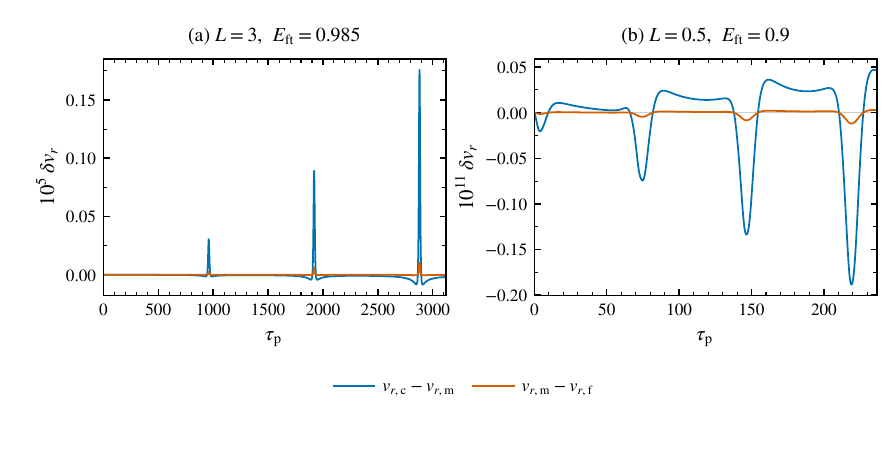}
\caption{Radial-velocity step-size comparisons for both orbit classes in the \(\tau=0.60\), \(\omega_{\rm ft}=0.90\) background. Blue and vermilion solid curves show coarse--medium and medium--fine differences, respectively. Subscripts c, m and f denote coarse, medium and fine integrations.}\label{fig:10}
\end{figure}

In a representative background, we compared the radial velocities of both orbit classes using three successively halved step sizes. The comparison integrations were continued piecewise across the boundaries of the metric-interpolation cells, with 60-digit arithmetic used for the core-penetrating case. The peak differences between successive resolutions decreased under step refinement, as shown in figure~\ref{fig:10}.

We also monitored four-velocity normalization along each orbit and compared the proper-time interval between successive periapses with independent quadrature of the radial energy equation. For the main integrations in all five backgrounds, normalization residuals were below \(6\times10^{-12}\) and the largest relative radial-period difference was below \(6\times10^{-10}\).

\subsection{Orbital morphology and parameter response}
\label{sec:orbital_response}

\begin{figure}[tp]\centering
\includegraphics[width=\linewidth]{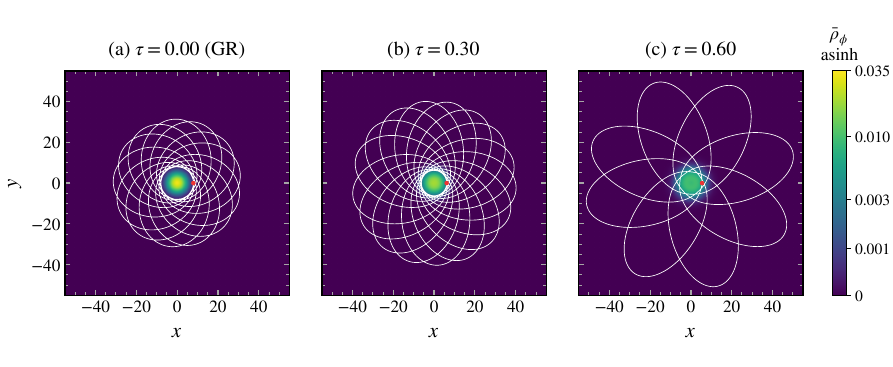}
\caption{Exterior grazing orbits at the common frequency \(\omega_{\rm ft}=0.90\) with \((L,E_{\rm ft})=(3,0.985)\), overlaid on the complex-scalar energy density; red dots mark the initial periapses. The density \(\bar\rho_\phi=\rho_\phi/8\) uses a common inverse-hyperbolic-sine color scale, with ticks showing values of \(\bar\rho_\phi\).}\label{fig:11}
\end{figure}

\begin{figure}[tp]\centering
\includegraphics[width=\linewidth]{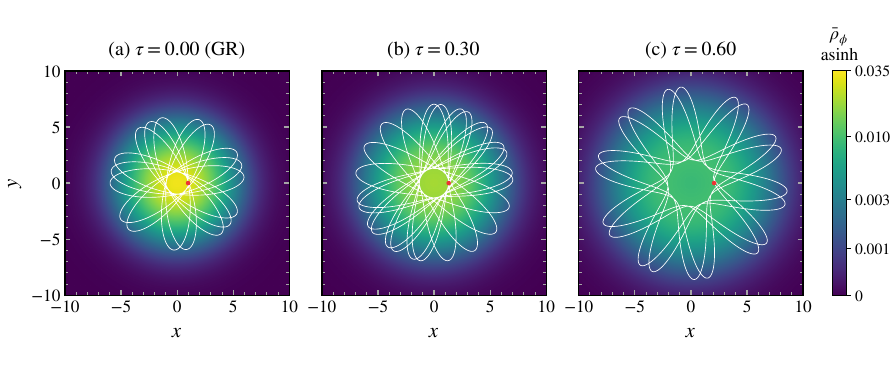}
\caption{Core-penetrating orbits at the common frequency \(\omega_{\rm ft}=0.90\) with \((L,E_{\rm ft})=(0.5,0.9)\), overlaid on the complex-scalar energy density; red dots mark the initial periapses. The density definition and common color scale are the same as in figure~\ref{fig:11}.}\label{fig:12}
\end{figure}

Comparing the orbits with the complex-scalar energy density from eq.~\eqref{eq:scalar_density_pressure}, we found that exterior grazing orbits mainly sampled larger radii, whereas core-penetrating orbits traversed the central bosonic matter distribution, as shown in figures~\ref{fig:11} and \ref{fig:12}. The shift in periapsis direction between successive radial cycles produced precessing rosette trajectories.

Denoting the periapsis and apoapsis radii by \(r_p\) and \(r_a\), respectively, we define the radial span and coordinate eccentricity as

\begin{equation}
\Delta r=r_a-r_p,
\qquad
\varepsilon_{\rm coord}
=\frac{r_a-r_p}{r_a+r_p}.
\end{equation}

Here \(\Delta r\) describes the absolute radial span, while \(\varepsilon_{\rm coord}\) characterizes the relative shape in the areal-radius coordinate. The proper period of a full radial oscillation and the azimuth accumulated over that period are

\begin{equation}
\mathcal T_{\rm p}
=2\int_{r_p}^{r_a}\frac{dr}{|v_r(r)|},
\end{equation}

\begin{equation}
\Delta\varphi
=2\int_{r_p}^{r_a}
\frac{L\,dr}{r^2|v_r(r)|},
\end{equation}

where the radial speed \(|v_r(r)|\) follows from the radial energy equation.

At fixed energy and angular momentum within each orbit class, changes in the redshift function \(a(r)\) modified the effective potential and shifted its intersections with the energy line, as shown in figure~\ref{fig:9}. As the path parameter increased, exterior grazing orbits developed smaller periapsis radii and larger apoapsis radii, increasing both their radial span and coordinate eccentricity (table~\ref{tab:grazing_orbits}). For core-penetrating orbits, both turning points moved outward and the radial span increased, but the relative increase in periapsis radius was larger. The resulting increase in \(r_p/r_a\) reduced the coordinate eccentricity, as shown in table~\ref{tab:penetrating_orbits}.

Across the five backgrounds, the proper radial period increased with the path parameter for both orbit classes, while the azimuth accumulated per radial period decreased (tables~\ref{tab:grazing_orbits} and \ref{tab:penetrating_orbits}). For exterior grazing orbits, \(\Delta\varphi\) changed from above \(2\pi\) to below \(2\pi\), so periapsis precession, defined by \(\delta\varphi=\Delta\varphi-2\pi\), reversed from prograde to retrograde. Core-penetrating orbits consistently had shorter radial periods, corresponding to faster radial oscillations in the core.

\begin{table}[tp]\centering\small

\renewcommand{\arraystretch}{1.22}
\begin{tabularx}{\textwidth}{@{}*{7}{>{\centering\arraybackslash}X}@{}}\toprule
\(\tau\) & \(r_p\) & \(r_a\) & \(\Delta r\) & \(\varepsilon_{\rm coord}\) & \(\mathcal T_{\rm p}\) & \(\Delta\varphi\) \\
\midrule
0.00 & 7.91445 & 31.33840 & 23.42395 & 0.596745 & 737.5960 & 7.24296 \\
0.15 & 6.91202 & 35.55018 & 28.63815 & 0.674439 & 777.1596 & 7.03542 \\
0.30 & 6.17920 & 40.31109 & 34.13189 & 0.734173 & 825.4529 & 6.64299 \\
0.45 & 5.70717 & 45.80940 & 40.10223 & 0.778434 & 885.5602 & 6.09381 \\
0.60 & 5.46029 & 52.21312 & 46.75283 & 0.810648 & 959.7302 & 5.47321 \\
\bottomrule\end{tabularx}\caption{Turning radii, shape and period measurements for exterior grazing orbits.}\label{tab:grazing_orbits}
\end{table}

\begin{table}[tp]\centering\small

\renewcommand{\arraystretch}{1.22}
\begin{tabularx}{\textwidth}{@{}*{7}{>{\centering\arraybackslash}X}@{}}\toprule
\(\tau\) & \(r_p\) & \(r_a\) & \(\Delta r\) & \(\varepsilon_{\rm coord}\) & \(\mathcal T_{\rm p}\) & \(\Delta\varphi\) \\
\midrule
0.00 & 0.97205 & 5.97643 & 5.00438 & 0.720213 & 52.5499 & 3.61752 \\
0.15 & 1.10199 & 6.44848 & 5.34649 & 0.708101 & 56.6479 & 3.34200 \\
0.30 & 1.30169 & 7.02621 & 5.72453 & 0.687392 & 61.5437 & 2.96214 \\
0.45 & 1.61234 & 7.73427 & 6.12193 & 0.654989 & 67.0621 & 2.45591 \\
0.60 & 2.06292 & 8.59678 & 6.53386 & 0.612949 & 72.8225 & 1.89885 \\
\bottomrule\end{tabularx}\caption{Turning radii, shape and period measurements for core-penetrating orbits.}\label{tab:penetrating_orbits}
\end{table}

\section{Quadrupole templates, normalized deviations and finite-window spectra}
\label{sec:waveforms}
\subsection{Construction of approximate gravitational waveforms}
\label{sec:quadrupole_templates}
Using the exterior grazing and core-penetrating orbits from section~\ref{sec:orbits}, we examine how changes in background geometry affect gravitational-wave amplitudes and phases within the quadrupole approximation.

During an inspiral, gravitational radiation removes energy and angular momentum, gradually changing orbital radius, eccentricity and period. Extreme-mass-ratio treatments usually separate fast orbital motion from slower radiation-driven evolution. Over a segment much shorter than the timescale for appreciable radiation-induced orbital change, energy and angular momentum may be held approximately constant and the motion described by a geodesic in a prescribed background\cite{BabakEtAl2007Kludge}. We use this approximation for short waveforms spanning several radial periods, retaining background-induced radial oscillations and precession while neglecting long-term dissipative drift. Following the numerical-kludge approach, we then map the relativistic trajectory into an auxiliary flat space and construct an approximate waveform from the time-dependent mass quadrupole\cite{BabakEtAl2007Kludge}.

For equatorial trajectories obtained by numerically integrating eq.~\eqref{eq:geodesic_system}, the particle position in auxiliary Cartesian coordinates is

\begin{equation}
\boldsymbol X
=
\bigl(r\cos\varphi,\;r\sin\varphi,\;0\bigr).
\end{equation}

To compare times across backgrounds, we use static clocks at the same areal radius \(r_{\rm obs}=48\) and define

\begin{equation}
T=a(r_{\rm obs})\,t.
\end{equation}

Each background uses its own \(a(r_{\rm obs})\). This radius specifies the comparison clock, rather than the location of a distant detector. Along the probe orbit, the time variables satisfy

\begin{equation}
\frac{dT}{d\tau_{\rm p}}
=
a(r_{\rm obs})
\frac{E_{\rm ft}}{a(r)^2},
\end{equation}

where \(\tau_{\rm p}\) is the probe proper time. The velocity and acceleration with respect to \(T\) are then

\begin{equation}
\boldsymbol v=\frac{d\boldsymbol X}{dT},
\qquad
\boldsymbol\gamma=\frac{d^2\boldsymbol X}{dT^2}.
\end{equation}

In the auxiliary flat coordinates, a probe of mass \(m_{\rm probe}\) has point-particle density

\begin{equation}
\rho_{\rm p}(T,\boldsymbol x)
=
m_{\rm probe}\,
\delta^{(3)}
\bigl[\boldsymbol x-\boldsymbol X(T)\bigr].
\end{equation}

Its symmetric trace-free mass quadrupole is

\begin{equation}
\begin{aligned}
I_{ij}(T)
&=
\int d^3x\,\rho_{\rm p}(T,\boldsymbol x)
\left(
x_i x_j-\frac13\delta_{ij}|\boldsymbol x|^2
\right)\\
&=
m_{\rm probe}
\left(
X_iX_j-\frac13\delta_{ij}|\boldsymbol X|^2
\right).
\end{aligned}
\end{equation}
\par

Factoring out the probe mass, we define the quadrupole per unit mass and its second time derivative,

\begin{equation}
\mathcal I_{ij}=\frac{I_{ij}}{m_{\rm probe}},
\qquad
S_{ij}=\frac{d^2\mathcal I_{ij}}{dT^2}.
\end{equation}

Differentiating the trajectory gives

\begin{equation}
S_{ij}
=
\gamma_iX_j+X_i\gamma_j+2v_iv_j
-\frac23\delta_{ij}
\left(
\boldsymbol\gamma\cdot\boldsymbol X
+|\boldsymbol v|^2
\right).
\end{equation}

We place the line of sight in the \(x\text{--}z\) plane and denote its angle to the orbital angular-momentum direction by \(i\). Two polarization basis vectors perpendicular to the line of sight are

\begin{equation}
\boldsymbol e_\theta
=
(\cos i,\;0,\;-\sin i),
\qquad
\boldsymbol e_\varphi
=
(0,\;1,\;0).
\end{equation}

Projecting \(S_{ij}\) onto these directions gives the plus and cross templates,

\begin{equation}
H_+
=
\frac12
\left(
e_\theta^i e_\theta^j
-
e_\varphi^i e_\varphi^j
\right)S_{ij},
\label{eq:template_plus}
\end{equation}

\begin{equation}
H_\times
=
e_\theta^i e_\varphi^j S_{ij}.
\label{eq:template_cross}
\end{equation}

We use \(i=\pi/3\) and a common polarization orientation and amplitude unit across backgrounds to define the dimensionless quadrupole templates \(H_+\) and \(H_\times\). Radiation generation and far-zone propagation are evaluated with the GR prescriptions, while Lorentz-breaking effects enter through the background-induced changes in orbital motion.

\subsection{Time-domain waveforms}
\label{sec:time_waveforms}
Using the energies and angular momenta specified for the two orbit classes, we compare both waveform polarizations at different path parameters. All backgrounds share the same initial azimuth, polarization orientation, amplitude unit and observer-time prescription \(T\), retaining background-induced amplitude and phase differences. Exterior pulses and sustained core-penetrating modulation also occur in the Bumblebee boson-star study\cite{LiuHuangWangYang2026}. Here we examine how these features respond to the parameter path in our model.

\begin{figure}[tp]\centering
\includegraphics[width=\linewidth]{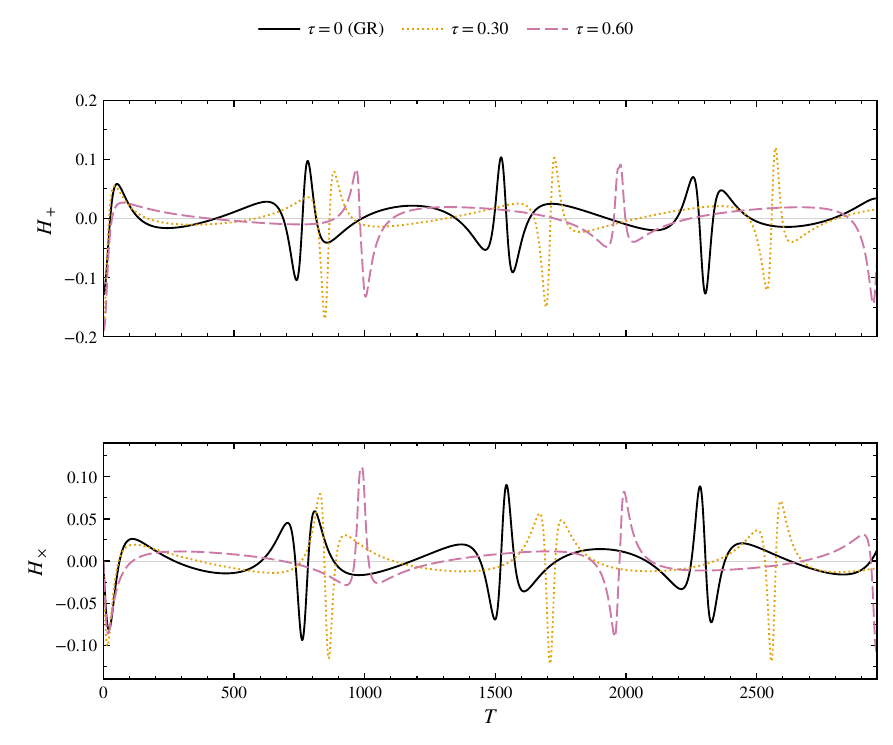}
\caption{Exterior grazing quadrupole templates \(H_+\) (upper) and \(H_\times\) (lower) as functions of dimensionless observer time \(T\). All curves use the same amplitude unit and plotting window.}\label{fig:13}
\end{figure}

As shown in figure~\ref{fig:13}, exterior grazing orbits produced a sequence of concentrated pulses separated by weaker, slowly varying oscillations. At large radii, the mass quadrupole changes slowly. Near periapsis, faster azimuthal motion and changes in the direction of motion produce a larger quadrupole change over a shorter interval, generating a prominent pulse. This morphology resembles periapsis radiation bursts in eccentric black-hole EMRIs\cite{BabakEtAl2007Kludge}.

\begin{figure}[tp]\centering
\includegraphics[width=\linewidth]{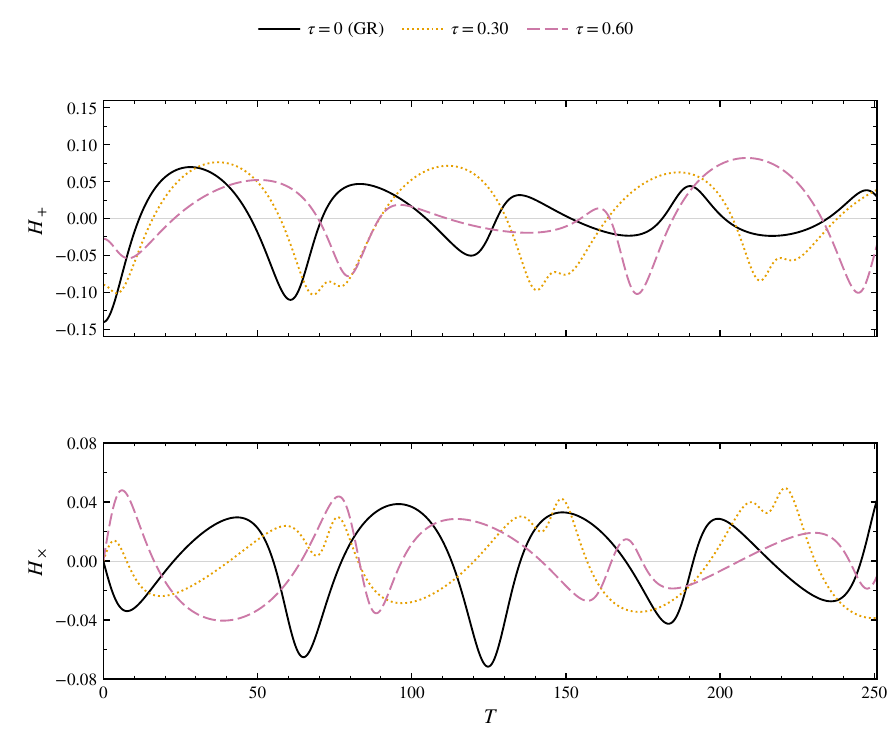}
\caption{Core-penetrating quadrupole templates \(H_+\) (upper) and \(H_\times\) (lower). The clock and projection prescriptions are the same as in figure~\ref{fig:13}; all curves use a common amplitude unit and plotting window.}\label{fig:14}
\end{figure}

Core-penetrating orbits repeatedly traversed the core of the bosonic matter distribution, producing sustained, amplitude-modulated oscillations, as shown in figure~\ref{fig:14}. Their shorter radial timescales also led to faster waveform variation. Precession places the particle at different azimuths when it returns to the same radius, changing the projections of position, velocity and acceleration onto fixed polarization directions. Waveforms from consecutive radial periods therefore do not repeat exactly.

As the path parameter increased, the strong exterior pulses became more widely spaced, and timing offsets between backgrounds accumulated over successive radial cycles. The core-penetrating waveforms also changed in oscillation pattern and local peak shape. Differences in radial motion and azimuthal advance shifted waveform peaks and zero crossings while changing the amplitudes of both polarizations. Peak amplitudes showed no common trend toward amplification or suppression; the changes involved both waveform shape and timing.

\subsection{Normalized waveform deviations from GR}
\label{sec:waveform_deviations}
The waveform amplitudes and peak times both change with the background, requiring a quantitative comparison at equal observer times. Following the comparison in Ref.~\cite{LiuHuangWangYang2026}, we choose a common window \(I=[0,T_{\rm w}]\) for each orbit class, keeping the same initial azimuth, observer-clock prescription and polarization orientation. We retain \(E_{\rm ft}\), \(L\) and the background frequency \(\omega_{\rm ft}=0.9\) within each class. Normalizing by the GR-template peak in the common window, we define

\begin{equation}
\Delta H_A(T;\tau)=\frac{|H_A(T;\tau)-H_A(T;0)|}{P_{A,0}},
\qquad P_{A,0}=\max_{T\in I}|H_A(T;0)|,
\qquad A\in\{+,\times\}.
\end{equation}
\par

The denominator is fixed within each orbit class and polarization. This preserves template differences in a common amplitude unit while avoiding division by the instantaneous GR waveform at its zero crossings. We apply no time shifts or time warping, and do not fit amplitudes separately to each curve. Maximum and root-mean-square deviations describe the largest local difference and overall departure within the window,

\begin{equation}
\Delta H_{A,\max}(\tau)=\max_{T\in I}\Delta H_A(T;\tau),
\qquad
\Delta H_{A,\mathrm{rms}}(\tau)
=\left[\frac{1}{T_{\rm w}}\int_I\Delta H_A(T;\tau)^2\,dT\right]^{1/2}.
\end{equation}

\begin{table}[tp]\centering\small

\renewcommand{\arraystretch}{1.22}
\begin{tabularx}{\textwidth}{@{}*{6}{>{\centering\arraybackslash}X}@{}}\toprule
Case & \(\tau\) & \(\Delta H_{+,\max}\) & \(\Delta H_{\times,\max}\) & \(\Delta H_{+,\mathrm{rms}}\) & \(\Delta H_{\times,\mathrm{rms}}\) \\
\midrule
Exterior grazing & 0.15 & 1.7356 & 1.8137 & 0.3408 & 0.3752 \\
Exterior grazing & 0.30 & 1.3463 & 1.3676 & 0.3248 & 0.3463 \\
Exterior grazing & 0.45 & 1.4873 & 1.4091 & 0.3224 & 0.3452 \\
Exterior grazing & 0.60 & 1.3746 & 1.3624 & 0.3297 & 0.3437 \\
Core penetration & 0.15 & 0.9057 & 1.1699 & 0.3900 & 0.5675 \\
Core penetration & 0.30 & 0.9377 & 1.1582 & 0.4255 & 0.5267 \\
Core penetration & 0.45 & 0.9730 & 1.2892 & 0.3498 & 0.5020 \\
Core penetration & 0.60 & 1.0847 & 1.3361 & 0.4629 & 0.6146 \\
\bottomrule\end{tabularx}\caption{Maximum and root-mean-square normalized template deviations over the common time window for each orbit class. The time coverage matches that used in the corresponding spectral analysis.}\label{tab:waveform_deviations}
\end{table}
\FloatBarrier

The normalized deviations in table~\ref{tab:waveform_deviations} combine amplitude changes with phase offsets caused by differences in orbital period and azimuthal advance per radial cycle. For exterior grazing orbits, a common observer time can coincide with a pulse in one background and a low-amplitude interval in another, making the maximum deviation sensitive to pulse timing. As these offsets accumulate, their interplay with amplitude changes can produce a nonmonotonic dependence of some maximum and root-mean-square deviations on \(\tau\). Each orbit class is evaluated at its own energy, angular momentum and comparison window.

\subsection{Characteristic strain spectra and comparison with LISA}
\label{sec:strain_spectra}

Pulse spacing and amplitude modulation in the time domain appear as different spectral-peak structures in the frequency domain. We convert the dimensionless templates in eqs.~\eqref{eq:template_plus} and \eqref{eq:template_cross} to physical strains. We then use Fourier analysis to compare the spectra of the two orbit classes and assess their overlap with LISA's sensitive band.

Physical units are restored using the GR far-zone quadrupole propagation prescription, neglecting cosmological redshift. The example assumes \(G=G_{\rm bare}\) for scale calibration and uses the nominal solar gravitational parameter to set the mass scale. We match the Wald mass of each background to the same physical central mass \(M\), determine its \(\mu\) from \(\widehat M_W=G_{\rm bare}\mu M\), and simultaneously restore field amplitudes and potential coefficients using the dimensionless relations in section~\ref{sec:static_configurations}. For the illustrative calibration \(M=10^6M_\odot\), the scalar masses of the five backgrounds are approximately \(\mu=(8.1\text{--}9.7)\times10^{-17}\,{\rm eV}\). Writing \(a_{48}=a(48)\), the template time and amplitude convert as

\begin{equation}
\begin{aligned}
t_0&=\frac{GM}{c^3\widehat M_W},\\
t_{\rm phys}&=\frac{t_0}{a_{48}}\,T,\\
h_A(t_{\rm phys})&=\frac{2Gm}{c^2D_L}\,a_{48}^{\,2}H_A(T).
\end{aligned}
\label{eq:physical_strain_conversion}
\end{equation}

Here \(\widehat M_W\) is the dimensionless Wald mass of the corresponding numerical background, \(m\) is the companion mass, and \(D_L\) is the luminosity distance. Changing the time normalization also changes the second time derivative of the quadrupole, so the strain conversion retains the factor \(a_{48}^{\,2}\).

All backgrounds have the common dimensionless scalar frequency \(\omega_{\rm ft}=0.90\). Within each orbit class, the numerical values of \(E_{\rm ft}\) and \(L\) are held fixed across backgrounds, as in section~\ref{sec:orbits}. Under the common central-mass matching, the corresponding scalar masses, potential coefficients and orbital length units vary between configurations. Denoting physical specific angular momentum by \(j\) and numerical radius by \(r\), we have

\begin{equation}
r_{\rm phys}
=ct_0r
=\frac{GM}{c^2}\frac{r}{\widehat M_W},
\qquad
\frac{j}{GM/c}
=\frac{L}{\widehat M_W}.
\label{eq:physical_radius_angular_momentum}
\end{equation}

Since \(\widehat M_W\) differs between backgrounds, the same numerical \(L\) corresponds to different physical specific angular momenta.

We subtracted the mean of each physical strain \(h_A(t_{\rm phys})\) and applied a Hann window. The Fourier transform of this mean-subtracted, windowed strain is denoted by \(\widetilde h_A(f)\), where \(A\in\{+,\times\}\). The characteristic strain is

\begin{equation}
h_c(f)=2f\sqrt{|\widetilde h_+(f)|^2+|\widetilde h_\times(f)|^2}.
\end{equation}

The LISA reference curve uses an analytic model containing instrumental noise and the Galactic confusion foreground\cite{RobsonCornishLiu2019}. In terms of its equivalent strain-noise power spectral density \(S_n(f)\), we define

\begin{equation}
h_n(f)=\sqrt{fS_n(f)}.
\end{equation}

\begin{figure}[tp]\centering
\includegraphics[width=\linewidth]{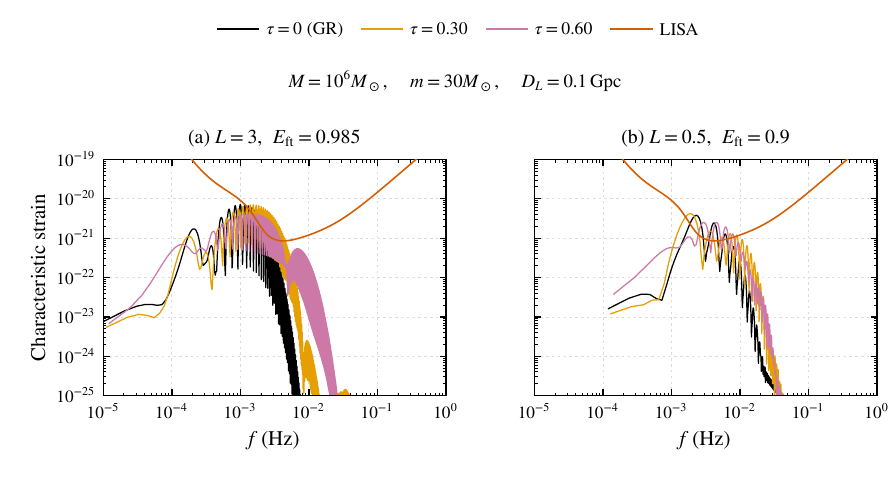}
\caption{Physical characteristic strain spectra and the LISA reference curve, with exterior grazing and core penetration in the left and right panels, respectively, for \(\tau=0,0.30,0.60\). Each background is matched to central Wald mass \(M=10^6M_\odot\), with companion mass \(m=30M_\odot\) and luminosity distance \(D_L=0.1\,{\rm Gpc}\); waveforms use their respective short windows, while the noise curve includes the Galactic confusion foreground for a four-year mission scenario.}\label{fig:15}
\end{figure}

We computed the spectra from 8192 uniformly spaced time samples and used 4096 samples to check sampling sensitivity. The physical waveform duration \(T_{\rm obs}\) sets the intrinsic Fourier spacing \(\Delta f=1/T_{\rm obs}\); fourfold zero padding of the windowed series gives a plotting spacing of \(\Delta f/4\).

Both orbit classes had multipeaked spectra. The selected core-penetrating cases had their dominant peaks at higher frequencies, consistent with their shorter orbital timescales, as shown in figure~\ref{fig:15}. Radial oscillations and azimuthal motion jointly determine the quadrupole frequencies, while the finite window and windowing procedure further affect peak widths and local shapes.

When each background is matched to the same physical Wald mass, peak shifts reflect both orbital motion and the physical-time conversion in eq.~\eqref{eq:physical_strain_conversion}. Within the finite windows used, the path parameter changed both dominant-peak positions and spectral amplitudes, but dominant frequencies showed no common monotonic trend. Both signal classes have spectral peaks above the adopted LISA reference curve.

Using the response-averaged noise model above, noise-weighted integration of signal power over the analyzed band gives the band signal-to-noise ratio\cite{RobsonCornishLiu2019},

\begin{equation}
\begin{aligned}
\rho_{\rm band}^{\,2}
&=4\int_{f_{\min}}^{f_{\max}}
\frac{|\widetilde h_+(f)|^2+|\widetilde h_\times(f)|^2}{S_n(f)}\,df\\
&=\int_{f_{\min}}^{f_{\max}}\left[\frac{h_c(f)}{h_n(f)}\right]^2d\ln f.
\end{aligned}
\end{equation}

The integration band corresponds to Fourier-grid indices \(k=1,\ldots,1024\). At the selected astrophysical scales and in their respective short windows, band signal-to-noise ratios ranged approximately from 0.95 to 2.21 for exterior grazing and from 1.62 to 2.04 for core penetration.

\section{Conclusions}
\label{sec:conclusions}
We investigated how Lorentz symmetry breaking affects mini-boson-star structure, bound orbits and approximate gravitational-wave signals in a hybrid model containing a dynamical unit timelike vector and a KR two-form. The symmetry-breaking fields affect gravity from the regular core to the far region. A finite asymptotic clock requires the coupling relation \(\xi_{\rm DD}=-c_M\), while the local principal analysis gives a positivity domain for the selected magnetic backgrounds. The unit timelike vector also contributes to the boundary energy, changing the relation between geometric mass and Wald energy. These fields therefore participate in the internal gravitational balance and affect the relation between the mass inferred from the far-field geometry and the conserved total energy.

In the representative fixed-frequency configurations, Lorentz breaking changes the local gravitational balance near the regular center. As the path parameter increases, the central local scalar frequency decreases. The central curvature of the scalar profile then changes sign, producing a nodeless distribution whose maximum lies at nonzero radius. Corrections to the near-center metric from the KR field also give an instantaneously stationary neutral probe an outward initial radial acceleration in the representative configuration, opposite to the GR reference. This provides a concrete example of a locally repulsive gravitational response inside a regular star, showing how Lorentz breaking can reshape the local gravitational balance in the core.

At the global level, the distinction between geometric mass and conserved energy changes how stellar compactness responds to the coupling path. As the path parameter increases, a unit of Wald energy corresponds to a larger geometric mass, allowing geometric compactness to increase even as the field distribution broadens. At the common frequency \(\omega_{\rm ft}=0.90\), the relative growth of Wald mass and radius largely cancels in their ratio, leaving the mass-conversion factor as the main source of the net compactness increase. At the four higher common frequencies, the stellar energy remains below that of the regular background plus free bosons, but the energy difference per unit boson rest mass approaches zero from below. At the lowest frequency, the stellar energy crosses above the reference value. The endpoint configurations are therefore geometrically more compact but less strongly bound relative to their reference states than their respective GR counterparts.

Lorentz breaking also changes the local low-frequency range accessible to the tracked static branches. As the mass and scalar-charge peaks rise, the first three frequency turns shift to higher frequencies. At fixed frequency \(\omega_{\rm ft}=0.78\), the two nodeless configurations eventually merge locally near \(\tau_c\simeq0.274\). In the critical neighborhood, redshift and radial geometry jointly raise the local lower frequency bound until the two branches meet at the prescribed frequency. The local merger marks the termination of the two tracked static branches on that fixed-frequency slice. The relative-binding-energy zero instead marks a reversal in the energy ordering of the star and its dissociation reference state.

Changes in the interior and outer geometry produce different responses in the two classes of bound orbits. At their respective fixed energies and angular momenta, exterior grazing orbits develop wider radial ranges and larger coordinate eccentricities. Core-penetrating orbits also span wider radial ranges, but their eccentricities decrease. This difference arises from changes in the effective potential across different radial regions and from the relative shifts of periapsis and apoapsis. The orbital-shape response to Lorentz breaking therefore depends on the region traversed by the companion. Exterior grazing and core penetration provide two orbital probes of the outer and core gravitational structures. Radial periods and the azimuth accumulated per period also vary with the background, and periapsis precession reverses from prograde to retrograde for the selected exterior grazing orbits.

In the fixed-background quadrupole approximation, these orbits encode gravitational information from different stellar regions in their waveforms. Exterior grazing orbits produce intermittent pulses resembling periapsis radiation bursts in eccentric black-hole EMRIs\cite{BabakEtAl2007Kludge}. They reflect the rapid quadrupole variation each time the companion returns to the periapsis region. Core-penetrating orbits repeatedly enter the horizonless interior and produce sustained, modulated oscillations, allowing the signal to sample the interior geometry repeatedly. As bound motion continues, differences in period and precession progressively separate waveform peaks and zero crossings between backgrounds. Lorentz-breaking parameter information is therefore present both in the amplitude and in the phase evolution over successive cycles, providing specific signal features for studying interior gravity through companion motion.

Spectral peak shifts and amplitude changes retain this dynamical information. The main peaks in the core-penetrating examples occur at higher frequencies because of their shorter orbital timescales. Parameter-dependent changes in period, precession and amplitude jointly alter the peak distribution. At the specified astrophysical scales and under the GR far-zone propagation prescription, both signal classes have peaks above the LISA reference curve. Their band signal-to-noise ratios remain of order unity within the respective short windows. These results provide concrete spectra and noise comparisons for further studies of how accumulated orbital-phase differences affect space-based gravitational-wave observations.

We adopted relatively large nonzero path parameters to make these physical effects visible. Future work could probe the small-coupling regime associated with observational speed constraints\cite{AbbottEtAl2017GW170817GRB} through long inspiral simulations that include gravitational-radiation reaction, dynamical friction and field perturbations induced by the companion. Combining such simulations with the LISA response would help determine whether accumulated phase differences become distinguishable in the presence of parameter degeneracies.

\appendix
\section{Explicit decomposition of the hybrid-field energy--momentum tensor}
\label{sec:hybrid_stress}
This appendix completes the covariant metric source in section~\ref{sec:covariant_equations}. All expressions use \(h_{\mu\nu}=\delta g_{\mu\nu}\), holding \(u^\mu\) and \(B_{\mu\nu}\) fixed in the variation, so \(\delta S_X=\tfrac12\int\sqrt{-g}\,T^{(X)\mu\nu}h_{\mu\nu}\,d^4x\) plus boundary terms. The decomposition preserves off-shell identities; the unit constraint and field equations are imposed only at the end. Integration by parts follows the covariant variational method\cite{IyerWald1994}.

\subsection{Connection response in the kinetic terms}
\label{sec:connection_response}
When varying the magnetic kinetic term with respect to the metric, we first use \(Q_{\mu\nu}=\widetilde B_{\mu\nu}\) as an algebraic intermediate variable, temporarily holding the covariant components of \(Q\) and \(B\) separately fixed. Their actual dual dependence is restored in the next subsection. This notation introduces no additional independent physical field. The coefficient of the connection variation is

\begin{equation}
\begin{aligned}
\mathcal C_\rho{}^{\lambda\nu}={}&
-Uu^{(\nu}V^{\lambda)}{}_\rho\\
&+c_E\left[u^{(\nu}W^{\lambda)\alpha}B_{\rho\alpha}
+E_\rho W^{(\lambda\nu)}\right]\\
&+c_M\left[u^{(\nu}Z^{\lambda)\alpha}Q_{\rho\alpha}
+M_\rho Z^{(\lambda\nu)}\right].
\end{aligned}
\end{equation}
Symmetrization likewise includes weight \(1/2\). Defining \(\mathcal C^{\rho\lambda\nu}=g^{\rho\sigma}\mathcal C_\sigma{}^{\lambda\nu}\), we obtain

\begin{equation}
\mathcal J^{\lambda\mu\nu}
=\mathcal C^{(\mu|\lambda|\nu)}-\frac12\mathcal C^{\lambda\mu\nu},\qquad
\mathcal C_\rho{}^{\lambda\nu}\delta\Gamma^\rho{}_{\lambda\nu}
=\mathcal J^{\lambda\mu\nu}\nabla_\lambda h_{\mu\nu}.
\end{equation}
Integrating the right-hand side by parts gives \(-2\nabla_\lambda\mathcal J^{\lambda\mu\nu}\) in \(T_0^{\mu\nu}\). The remaining algebraic terms arise from the volume factor, index contractions, potential and unit constraint, and are given in the main text. Here \(\mathcal C_\rho{}^{\lambda\nu}\) is the coefficient of \(\delta\Gamma^\rho{}_{\lambda\nu}\); it is distinct from the radial constraint \(\mathcal C\) in section~\ref{sec:radial_equations}.

\subsection{Metric response of the Hodge dual}
\label{sec:hodge_response}
Even at fixed covariant two-form \(B_{\mu\nu}\), a metric variation changes \(Q_{\alpha\beta}\),

\begin{equation}
\delta Q_{\alpha\beta}
=\left[\frac12g^{\mu\nu}Q_{\alpha\beta}
-\epsilon_{\alpha\beta\rho\sigma}g^{\rho(\mu}B^{\nu)\sigma}\right]h_{\mu\nu}.
\end{equation}
Varying the magnetic kinetic and potential terms first with respect to the intermediate variable \(Q\) gives the explicit Euler coefficient

\begin{equation}
\mathcal E_Q^{\alpha\beta}
=\nabla_\lambda\left(c_Mu^{[\alpha}Z^{\lambda\beta]}\right)
-\lambda(M^2-v^2)u^{[\alpha}M^{\beta]}.
\end{equation}
All antisymmetric indices are summed. The quantity \(\mathcal E_Q\) is only a coefficient in the chain-rule variation; we do not separately impose \(\mathcal E_Q=0\). Integrating \(\nabla\delta Q\) by parts before substituting the dual variation gives the required correction,

\begin{equation}
T_\star^{\mu\nu}
=g^{\mu\nu}\mathcal E_Q^{\alpha\beta}Q_{\alpha\beta}
-2\mathcal E_Q^{\alpha\beta}\epsilon_{\alpha\beta\rho\sigma}
g^{\rho(\mu}B^{\nu)\sigma}.
\end{equation}
This is the additional metric response at fixed \(B\) rather than fixed \(\widetilde B\). The dual dependence of the curvature coupling is included in the next subsection and is not counted again in \(T_\star\).

\subsection{Double-dual curvature coupling}
\label{sec:dd_stress}
To shorten the index expressions, write \(\mathcal D^{\mu\nu}=\widetilde B^{\mu\nu}=\epsilon^{\mu\nu\rho\sigma}B_{\rho\sigma}/2\). With our curvature and orientation conventions, the unit-coupling curvature density is

\begin{equation}
\mathcal F_{\rm DD}
=\frac14L_{\alpha\beta\gamma\delta}B^{\alpha\beta}B^{\gamma\delta}
=-\frac14R_{\alpha\beta\gamma\delta}
\mathcal D^{\alpha\beta}\mathcal D^{\gamma\delta}.
\end{equation}
Two covariant integrations by parts can be expressed through the tensor

\begin{equation}
\mathcal V^{sbd}
=\frac14\left[
\nabla_c(\mathcal D^{sb}\mathcal D^{cd})
+\nabla_c(\mathcal D^{sd}\mathcal D^{cb})\right].
\end{equation}
The complete energy--momentum tensor for unit coupling is

\begin{equation}
\begin{aligned}
T_{\rm DD}^{\mu\nu}={}&-g^{\mu\nu}\mathcal F_{\rm DD}
-\frac12\mathcal D^{(\mu|b}\mathcal D^{cd}R^{|\nu)}{}_{bcd}\\
&-2\nabla_d\mathcal V^{(\mu\nu)d}
+\nabla_s\mathcal V^{s\mu\nu}.
\end{aligned}
\end{equation}
The actual contribution is \(\xi_{\rm DD}T_{\rm DD}^{\mu\nu}\), which combines with \(T_0\) in the main text and \(T_\star\) in this appendix to form the complete hybrid-field energy--momentum tensor. The algebraic curvature terms retain the variation of index lowering in \(R_{\alpha\beta\gamma\delta}=g_{\alpha\rho}R^\rho{}_{\beta\gamma\delta}\), while the derivative terms arise from the connection variation.

\section{Reduction and positivity domain of the local principal part}
\label{sec:principal_part}

\subsection{Local quadratic form and auxiliary constraints}
\label{sec:principal_reduction}

Along the coupling path of section~\ref{sec:static_configurations} and with the same dimensionless normalization, we freeze principal coefficients in a local orthonormal frame at a background point. The unit vector is aligned with the local time direction and the background is purely magnetic, \(\bar E_i=0\). We align an arbitrary nonzero spatial wavevector with the \(z\) axis, then rotate about that axis so that the magnetic background is \(\bar M_i=(b_\perp,0,b_\parallel)\). We choose the gauge \(h_{zz}=h_{xz}=h_{yz}=\delta u_z=0\), where \(h_{\mu\nu}=\delta g_{\mu\nu}\), and use the unit constraint to eliminate the temporal vector perturbation. The remaining variables are ordered as

\begin{equation}
\chi=(s,p_\gamma,x_\gamma,\nu_x,\nu_y,f_x,f_y,f_z,n_x,n_y,n_z)^T.
\label{eq:principal_perturbation_vector}
\end{equation}

Here \(h_{xx}=s+p_\gamma\), \(h_{yy}=s-p_\gamma\), \(h_{xy}=x_\gamma\), \(\nu_i=\delta u_i\) and \(\delta M_i=n_i\); the electric perturbation is written as \(\delta E_i=f_i+\nu_j\epsilon_{jik}\bar M_k\). The two real scalar perturbations form a separate, positive-definite canonical kinetic block in the principal part.

We write \(h_{00}=-2\ell\) and \(h_{0i}=\beta_i\), and define \(\boldsymbol{v}=\partial_t\chi\), \(\boldsymbol{w}=\partial_z\chi\) and \(\boldsymbol{y}=\allowbreak\partial_z(\ell,\allowbreak\beta_x,\allowbreak\beta_y,\allowbreak\beta_z)^T\). Expanding the full action to quadratic order and integrating by parts, while retaining the curvature-mixing terms, gives the principal Lagrangian

\begin{equation}
\mathcal L_{\rm pr}
=\frac12\boldsymbol{v}^TK_0\boldsymbol{v}
+\boldsymbol{v}^TC_0\boldsymbol{w}
+\frac12\boldsymbol{w}^TH_0\boldsymbol{w}
+\boldsymbol{y}^T(L_t\boldsymbol{v}+L_z\boldsymbol{w})
+\frac12\boldsymbol{y}^TA\boldsymbol{y}.
\label{eq:principal_lagrangian}
\end{equation}

The auxiliary equation is \(A\boldsymbol{y}+L_t\boldsymbol{v}+L_z\boldsymbol{w}=0\). When \(A\) is invertible, eliminating \(\boldsymbol{y}\) yields

\begin{equation}
\begin{aligned}
K&=K_0-L_t^TA^{-1}L_t,\\
G&=-H_0+L_z^TA^{-1}L_z,\\
C&=C_0-L_t^TA^{-1}L_z,\\
\mathcal L_{\rm pr,red}
&=\frac12\boldsymbol{v}^TK\boldsymbol{v}
+\boldsymbol{v}^TC\boldsymbol{w}
-\frac12\boldsymbol{w}^TG\boldsymbol{w}.
\end{aligned}
\label{eq:principal_schur_reduction}
\end{equation}

\subsection{Determinant factorization and the nondegenerate domain}
\label{sec:principal_nondegeneracy}

With \(P=b_\perp^2\), \(Z=b_\parallel^2\) and \(U_B=P+Z\le1\), define

\begin{equation}
\begin{aligned}
D_1&=8+8P-2\tau-6Z\tau+3PZ\tau+2P^2\tau,\\
D_2&=-4+\tau+3Z\tau+P\tau.
\end{aligned}
\label{eq:principal_det_denominators}
\end{equation}

The quadratic form above gives \(\det A=(1+P)\tau^2D_1D_2/8\). The reduced-matrix entries are rational functions with common denominator \(\tau(1+P)D_1D_2\), and their determinants factorize as

\begin{equation}
\begin{aligned}
\det K&=\frac{\tau^7F_1^2F_2^2F_3}{16(1+P)D_1D_2},\\
\det G&=-\frac{\tau^7L_1L_2L_3\mathcal P_G}{32(1+P)D_1D_2},
\end{aligned}
\label{eq:principal_determinants}
\end{equation}

where

\begin{equation}
\begin{aligned}
F_1&=-4+(1+U_B)\tau,\\
F_2&=-8+(2+7U_B)\tau,\\
F_3&=-32+(4+32U_B)\tau+(1+5U_B+2U_B^2)\tau^2,
\end{aligned}
\label{eq:principal_kinetic_factors}
\end{equation}

\begin{equation}
\begin{aligned}
L_1&=8+(3Z-P-1)\tau,\\
L_2&=8+(2Z+P)\tau,\\
L_3&=8+(3Z+2P-1)\tau,
\end{aligned}
\label{eq:principal_gradient_factors}
\end{equation}

\begin{equation}
\mathcal P_G
=128-(16+96Z-32P)\tau-8ZU_B\tau^2
+Z(U_B+2U_B^2+4Z^2)\tau^3.
\label{eq:principal_gradient_polynomial}
\end{equation}

Write \(\tau_{\rm kin}=(\sqrt{145}-9)/4<4/5\). For \(0<\tau<\tau_{\rm kin}\) and \(P+Z\le1\), we have \(D_1\ge8-8\tau>0\) and \(D_2\le-4+4\tau<0\), while \(F_1\le-4+2\tau<0\) and \(F_2\le-8+9\tau<0\). The remaining factors satisfy

\begin{equation}
\begin{aligned}
F_3&\le4(2\tau^2+9\tau-8)<0,\\
L_1&\ge8-2\tau>0,\qquad L_2\ge8,\qquad L_3\ge8-\tau>0,\\
\mathcal P_G&\ge128-112\tau-8\tau^2>\frac{832}{25}>0.
\end{aligned}
\label{eq:principal_factor_bounds}
\end{equation}

Thus \(A\) is invertible in this domain, while \(K\) and \(G\) are continuous real symmetric matrices with nonzero determinants throughout.

\subsection{Positivity at zero magnetic amplitude and continuous extension}
\label{sec:principal_continuation}

At \(b_\perp=b_\parallel=0\), with the ordering of \(\chi\) specified above, the reduced matrices become

\begin{equation}
\begin{aligned}
K\big|_{\bar M=0}
&=\operatorname{diag}\!\left(
\frac{(4-\tau)(8+\tau)}{2\tau},
\frac{4-\tau}{2}I_2,\tau I_8\right),\\
G\big|_{\bar M=0}
&=\operatorname{diag}\!\left(
\frac{2(8-\tau)}{\tau},2I_2,
\frac{\tau(8-\tau)}{2(4-\tau)}I_2,\tau I_6\right).
\end{aligned}
\label{eq:principal_zero_magnetic_matrices}
\end{equation}

Here \(I_n\) is the \(n\)-dimensional identity matrix. All diagonal entries are positive for \(0<\tau<\tau_{\rm kin}\). For fixed \(\tau\) in this interval and any magnetic background satisfying \(b_\perp^2+b_\parallel^2\le1\), we vary the amplitude continuously along \((b_\perp,b_\parallel)\mapsto\gamma(b_\perp,b_\parallel)\), with \(0\le\gamma\le1\). The entire path remains in the nondegenerate domain above. Eigenvalues of real symmetric matrices vary continuously with \(\gamma\), and the nonzero determinants prevent them from crossing zero. Hence \(K\) and \(G\) remain positive definite along the path. Since the initial spatial-wavevector direction was arbitrary, the resulting condition covers all spatial propagation directions,

\begin{equation}
K>0,\qquad G>0,\qquad
0<\tau<\frac{\sqrt{145}-9}{4},\qquad
b_\perp^2+b_\parallel^2\le1.
\label{eq:principal_positivity_domain}
\end{equation}

For the configurations and control profiles at nonzero \(\tau\) used in the main text, all magnetic-amplitude samples taken inside the radial interpolation segments satisfy \(0<b<1\).

\section{Wald mass and finite-tail prescription}
\label{sec:wald_mass}
\subsection{Wald surface variation and radial momenta}
\label{sec:wald_surface}
We evaluate the surface variation in the normalization of the numerical action \(\widehat S\). Denoting all dynamical fields by \(\Phi\) and the Lagrangian four-form by \(\boldsymbol L\), the covariant variation and diffeomorphism Noether current satisfy\cite{IyerWald1994,Foster2006NoetherCharges}

\begin{equation}
\begin{aligned}
\delta\boldsymbol L&=\boldsymbol E_\Phi\cdot\delta\Phi
+d\boldsymbol\Theta(\Phi,\delta\Phi),\\
\boldsymbol J_\xi&=\boldsymbol\Theta(\Phi,\mathcal L_\xi\Phi)
-\iota_\xi\boldsymbol L
\ \overset{\rm on\ shell}{=}\ d\boldsymbol Q_\xi.
\end{aligned}
\end{equation}
We evaluate the spherical surface variation while holding \(\xi=\partial_t\), the couplings and the asymptotic time normalization \(a_\infty=1\) fixed. With the boundary-term convention used for the static radial density, it takes the form

\begin{equation}
\mathfrak k_t(R)
\equiv\int_{S_R}\left(\delta\boldsymbol Q_{\partial_t}
-\iota_{\partial_t}\boldsymbol\Theta\right)
=4\pi\left[-a\,\delta p_a+p_b\,\delta b+p_\psi\,\delta\psi\right]_{r=R}.
\end{equation}
The corresponding radial momenta are

\begin{equation}
\begin{aligned}
p_a&=\frac{\partial L_{\rm stat}}{\partial a'}
=\sqrt N\,r\left[8+\tau rA-2\tau b(b+rb')\right],\\
p_b&=\frac{\partial L_{\rm stat}}{\partial b'}
=-\tau a\sqrt N\,r^2(b'+2bA),\\
p_\psi&=\frac{\partial L_{\rm stat}}{\partial\psi'}
=-2a\sqrt N\,r^2\psi'.
\end{aligned}
\end{equation}
This combination includes the unit-vector, two-form and curvature-coupling contributions. The acceleration kinetic term of the unit timelike vector contributes \(-4\pi U\sqrt{N_\infty}\,\delta h\) to the asymptotic surface variation, with \(U=\tau\) along the selected coupling path. Taking the limit within the static asymptotic tail class of section~\ref{sec:model}, the exponentially decaying scalar and subleading two-form variations do not contribute to the final constant term, giving \(\delta\hat E\) in section~\ref{sec:physical_quantities}. The finite-sphere variation one-form is used to evaluate this asymptotic limit; it does not define an additional radial Wald quasilocal energy.

\subsection{Finite-boundary tail coefficients and frequency prescription}
\label{sec:finite_tail}
For the formal expansion in section~\ref{sec:numerical_method}, the original radial equations determine

\begin{equation}
\begin{aligned}
A_2(h,\tau)&=-\frac{h^2}{2}
+\frac{4\tau}{(4-\tau)(8-3\tau)},\\
N_2(h,\tau)&=-\frac{2\tau h^2}{(4-\tau)^2}
-\frac{16\tau(8-5\tau)}{(4-\tau)^3(8-3\tau)}.
\end{aligned}
\end{equation}
Here \(N_2\) is the subleading coefficient of \(N\) itself. We obtain an initial estimate \(h_0\) of the asymptotic coefficient \(h\) from the finite-boundary value \(N(R)\), then use the subleading term to form the corrected estimate \(h_1\),

\begin{equation}
h_0=\frac R2\left[1-\frac{N(R)}{N_\infty}\right],\qquad
h_1=h_0+\frac{N_2(h_0,\tau)}{2N_\infty R}.
\end{equation}
Substituting \(h_1\) into \(\mathcal A_R\) in section~\ref{sec:numerical_method} gives the finite-tail frequency \(\omega_{\rm ft}\) used in the calculations. At the GR endpoint, \(A_2=-h^2/2\) and \(N_2=0\), consistent with the second-order expansion of \(\sqrt{1-2h/r}\). This prescription uses a finite-order tail truncation. Numerical comparisons on representative configurations assess its sensitivity to the outer domain and time normalization.

The fourth-order forced-tail coefficient used by the coupled magnetic outer-wall condition in section~\ref{sec:numerical_method} is

\begin{equation}
b_4(h_1,\tau)=
\frac{2[-384+496\tau-124\tau^2+\tau(32-20\tau+3\tau^2)h_1^2]}
{(4-\tau)^3(8-3\tau)}.
\label{eq:magnetic_fourth_order_tail}
\end{equation}

\acknowledgments

We thank Prof. Zhen-Hua Zhao for sharing his numerical code and providing guidance on boson-star research. 
This work is supported by the National Natural Science Foundation of China (Grants No. 11305119), the Natural Science Basic Research Plan in Shaanxi Province of China (Program No. 2020JM-198), and the 111 Project (B17035).

\bibliographystyle{JHEP}
\bibliography{references}

@article{AbbottEtAl2016GW150914,
  author = {{LIGO Scientific Collaboration} and {Virgo Collaboration}},
  title = {{Observation of Gravitational Waves from a Binary Black Hole Merger}},
  journal = {Physical Review Letters},
  volume = {116},
  pages = {061102},
  year = {2016},
  doi = {10.1103/PhysRevLett.116.061102},
  eprint = {1602.03837},
  archivePrefix = {arXiv},
  url = {https://arxiv.org/abs/1602.03837}
}

@article{AbbottEtAl2017GW170817GRB,
  author = {{LIGO Scientific Collaboration} and {Virgo Collaboration} and {Fermi Gamma-Ray Burst Monitor} and {INTEGRAL}},
  title = {{Gravitational Waves and Gamma-rays from a Binary Neutron Star Merger: GW170817 and GRB 170817A}},
  journal = {The Astrophysical Journal Letters},
  volume = {848},
  pages = {L13},
  year = {2017},
  doi = {10.3847/2041-8213/aa920c},
  eprint = {1710.05834},
  archivePrefix = {arXiv},
  url = {https://arxiv.org/abs/1710.05834}
}

@article{AbbottEtAl2016GW150914Tests,
  author = {{LIGO Scientific Collaboration} and {Virgo Collaboration}},
  title = {{Tests of general relativity with GW150914}},
  journal = {Physical Review Letters},
  volume = {116},
  pages = {221101},
  year = {2016},
  doi = {10.1103/PhysRevLett.116.221101},
  eprint = {1602.03841},
  archivePrefix = {arXiv},
  url = {https://arxiv.org/abs/1602.03841}
}

@article{BertiEtAl2015Tests,
  author = {Berti, Emanuele and Barausse, Enrico and Cardoso, Vitor and others},
  title = {{Testing General Relativity with Present and Future Astrophysical Observations}},
  journal = {Classical and Quantum Gravity},
  volume = {32},
  pages = {243001},
  year = {2015},
  doi = {10.1088/0264-9381/32/24/243001},
  eprint = {1501.07274},
  archivePrefix = {arXiv},
  url = {https://arxiv.org/abs/1501.07274}
}

@article{KosteleckySamuel1989,
  author = {Kosteleck{\'y}, V. Alan and Samuel, Stuart},
  title = {{Spontaneous breaking of Lorentz symmetry in string theory}},
  journal = {Physical Review D},
  volume = {39},
  pages = {683--685},
  year = {1989},
  doi = {10.1103/PhysRevD.39.683},
  url = {https://doi.org/10.1103/PhysRevD.39.683}
}

@article{ColladayKostelecky1998,
  author = {Colladay, Don and Kosteleck{\'y}, V. Alan},
  title = {{Lorentz-Violating Extension of the Standard Model}},
  journal = {Physical Review D},
  volume = {58},
  pages = {116002},
  year = {1998},
  doi = {10.1103/PhysRevD.58.116002},
  eprint = {hep-ph/9809521},
  archivePrefix = {arXiv},
  url = {https://arxiv.org/abs/hep-ph/9809521}
}

@article{Kostelecky2004GravitySME,
  author = {Kosteleck{\'y}, V. Alan},
  title = {{Gravity, Lorentz Violation, and the Standard Model}},
  journal = {Physical Review D},
  volume = {69},
  pages = {105009},
  year = {2004},
  doi = {10.1103/PhysRevD.69.105009},
  eprint = {hep-th/0312310},
  archivePrefix = {arXiv},
  url = {https://arxiv.org/abs/hep-th/0312310}
}

@article{KalbRamond1974,
  author = {Kalb, Michael and Ramond, P.},
  title = {{Classical direct interstring action}},
  journal = {Physical Review D},
  volume = {9},
  pages = {2273},
  year = {1974},
  doi = {10.1103/PhysRevD.9.2273},
  url = {https://doi.org/10.1103/PhysRevD.9.2273}
}

@article{AltschulBaileyKostelecky2010,
  author = {Altschul, Brett and Bailey, Quentin G. and Kosteleck{\'y}, V. Alan},
  title = {{Lorentz violation with an antisymmetric tensor}},
  journal = {Physical Review D},
  volume = {81},
  pages = {065028},
  year = {2010},
  doi = {10.1103/PhysRevD.81.065028},
  eprint = {0912.4852},
  archivePrefix = {arXiv},
  url = {https://doi.org/10.1103/PhysRevD.81.065028}
}

@article{Hernaski2016AntisymmetricLorentzBreaking,
  author = {Hernaski, Carlos A.},
  title = {{Spontaneous breaking of {Lorentz} symmetry with an antisymmetric tensor}},
  journal = {Physical Review D},
  year = {2016},
  volume = {94},
  pages = {105004},
  doi = {10.1103/PhysRevD.94.105004},
  eprint = {1608.00829},
  archivePrefix = {arXiv},
  url = {https://arxiv.org/pdf/1608.00829}
}

@article{ChaplineManton1983,
  author = {Chapline, G. F. and Manton, N. S.},
  title = {{Unification of Yang-Mills theory and supergravity in ten dimensions}},
  journal = {Physics Letters B},
  volume = {120},
  pages = {105--109},
  year = {1983},
  doi = {10.1016/0370-2693(83)90633-0},
  url = {https://doi.org/10.1016/0370-2693(83)90633-0}
}

@article{GreenSchwarz1984Anomaly,
  author = {Green, Michael B. and Schwarz, John H.},
  title = {{Anomaly cancellations in supersymmetric D = 10 gauge theory and superstring theory}},
  journal = {Physics Letters B},
  volume = {149},
  pages = {117--122},
  year = {1984},
  doi = {10.1016/0370-2693(84)91565-X},
  url = {https://doi.org/10.1016/0370-2693(84)91565-X}
}

@article{CallanEtAl1985BackgroundFields,
  author = {Callan, Jr., Curtis G. and Friedan, D. and Martinec, E. J. and Perry, M. J.},
  title = {{Strings in background fields}},
  journal = {Nuclear Physics B},
  volume = {262},
  pages = {593--609},
  year = {1985},
  doi = {10.1016/0550-3213(85)90506-1},
  url = {https://doi.org/10.1016/0550-3213(85)90506-1}
}

@article{FradkinTseytlin1985EffectiveFields,
  author = {Fradkin, E. S. and Tseytlin, A. A.},
  title = {{Effective field theory from quantized strings}},
  journal = {Physics Letters B},
  volume = {158},
  pages = {316--322},
  year = {1985},
  doi = {10.1016/0370-2693(85)91190-6},
  url = {https://doi.org/10.1016/0370-2693(85)91190-6}
}

@article{Sen1985HeteroticEquations,
  author = {Sen, Ashoke},
  title = {{Equations of Motion for the Heterotic String Theory from the Conformal Invariance of the Sigma Model}},
  journal = {Physical Review Letters},
  volume = {55},
  pages = {1846},
  year = {1985},
  doi = {10.1103/PhysRevLett.55.1846},
  url = {https://doi.org/10.1103/PhysRevLett.55.1846}
}

@article{CallanKlebanovPerry1986,
  author = {Callan, Curtis G. and Klebanov, Igor R. and Perry, M. J.},
  title = {{String theory effective actions}},
  journal = {Nuclear Physics B},
  volume = {278},
  pages = {78--90},
  year = {1986},
  doi = {10.1016/0550-3213(86)90107-0},
  url = {https://doi.org/10.1016/0550-3213(86)90107-0}
}

@article{CremmerScherk1974,
  author = {Cremmer, E. and Scherk, J.},
  title = {{Spontaneous dynamical breaking of gauge symmetry in dual models}},
  journal = {Nuclear Physics B},
  volume = {72},
  pages = {117--124},
  year = {1974},
  doi = {10.1016/0550-3213(74)90224-7},
  url = {https://doi.org/10.1016/0550-3213(74)90224-7}
}

@article{FreedmanTownsend1981,
  author = {Freedman, Daniel Z. and Townsend, P. K.},
  title = {{Antisymmetric tensor gauge theories and non-linear sigma-models}},
  journal = {Nuclear Physics B},
  volume = {177},
  pages = {282--296},
  year = {1981},
  doi = {10.1016/0550-3213(81)90392-8},
  url = {https://doi.org/10.1016/0550-3213(81)90392-8}
}

@article{DeAlwisGrisaruMezincescu1987,
  author = {de Alwis, S. P. and Grisaru, M. T. and Mezincescu, L.},
  title = {{Unitarity in antisymmetric tensor gauge theories}},
  journal = {Physics Letters B},
  volume = {190},
  pages = {122--126},
  year = {1987},
  doi = {10.1016/0370-2693(87)90850-1},
  url = {https://doi.org/10.1016/0370-2693(87)90850-1}
}

@article{Buscher1987BackgroundSymmetry,
  author = {Buscher, T. H.},
  title = {{A symmetry of the string background field equations}},
  journal = {Physics Letters B},
  volume = {194},
  pages = {59--62},
  year = {1987},
  doi = {10.1016/0370-2693(87)90769-6},
  url = {https://doi.org/10.1016/0370-2693(87)90769-6}
}

@article{Buscher1988QuantumDuality,
  author = {Buscher, T. H.},
  title = {{Path-integral derivation of quantum duality in nonlinear sigma-models}},
  journal = {Physics Letters B},
  volume = {201},
  pages = {466--472},
  year = {1988},
  doi = {10.1016/0370-2693(88)90602-8},
  url = {https://doi.org/10.1016/0370-2693(88)90602-8}
}

@article{DuffVanNieuwenhuizen1980,
  author = {Duff, M. J. and van Nieuwenhuizen, P.},
  title = {{Quantum inequivalence of different field representations}},
  journal = {Physics Letters B},
  volume = {94},
  pages = {179--182},
  year = {1980},
  doi = {10.1016/0370-2693(80)90852-7},
  url = {https://doi.org/10.1016/0370-2693(80)90852-7}
}

@article{AokiBeltranJimenezFigueruelo2023,
  author = {Aoki, Katsuki and Beltr{\'a}n Jim{\'e}nez, Jose and Figueruelo, David},
  title = {{Some disquisitions on cosmological 2-form dualities}},
  journal = {Journal of Cosmology and Astroparticle Physics},
  year = {2023},
  volume = {04},
  pages = {059},
  doi = {10.1088/1475-7516/2023/04/059},
  eprint = {2212.12427},
  archivePrefix = {arXiv},
  url = {https://arxiv.org/html/2212.12427v2}
}

@article{AashishPanda2019QuantumLorentz,
  author = {Aashish, Sandeep and Panda, Sukanta},
  title = {{Quantum aspects of antisymmetric tensor field with spontaneous Lorentz violation}},
  journal = {Physical Review D},
  volume = {100},
  pages = {065010},
  year = {2019},
  doi = {10.1103/PhysRevD.100.065010},
  eprint = {1903.11364},
  archivePrefix = {arXiv},
  url = {https://arxiv.org/abs/1903.11364}
}

@article{Seifert2019SingularHamiltonians,
  author = {Seifert, Michael D.},
  title = {{Singular {Hamiltonians} in models with spontaneous {Lorentz} symmetry breaking}},
  journal = {Physical Review D},
  year = {2019},
  volume = {100},
  pages = {065017},
  doi = {10.1103/PhysRevD.100.065017},
  eprint = {1903.06140},
  archivePrefix = {arXiv},
  url = {https://arxiv.org/abs/1903.06140}
}

@article{Potting2024StableLorentzTensor,
  author = {Potting, Robertus},
  title = {{Stable {Lorentz}-breaking model for an antisymmetric two-tensor}},
  journal = {Physical Review D},
  year = {2024},
  volume = {110},
  pages = {045014},
  doi = {10.1103/PhysRevD.110.045014},
  eprint = {2311.03159},
  archivePrefix = {arXiv},
  url = {https://doi.org/10.1103/PhysRevD.110.045014}
}

@article{HeisenbergTrenkler2020,
  author = {Heisenberg, Lavinia and Trenkler, Georg},
  title = {{Generalization of the 2-form interactions}},
  journal = {Journal of Cosmology and Astroparticle Physics},
  year = {2020},
  volume = {05},
  pages = {019},
  doi = {10.1088/1475-7516/2020/05/019},
  eprint = {1908.09328},
  archivePrefix = {arXiv},
  url = {https://arxiv.org/html/1908.09328v1}
}

@article{HoriiMurataKobayashi2025,
  author = {Horii, Yuki and Murata, Tomoaki and Kobayashi, Tsutomu},
  title = {{Ghost-free two-form fields in cosmology: implications for gravitational parity violation}},
  journal = {Physical Review D},
  volume = {113},
  pages = {123539},
  year = {2026},
  doi = {10.1103/wlbr-21sc},
  eprint = {2512.17348},
  archivePrefix = {arXiv},
  primaryClass = {gr-qc},
  url = {https://arxiv.org/html/2512.17348v1}
}

@article{UnluturkRamazanoglu2024PFormEvolution,
  author = {{\"U}nl{\"u}t{\"u}rk, K{\i}van{\c c} {\.{I}}. and Ramazano{\u g}lu, Fethi M.},
  title = {{Aspects of time evolution in {$p$}-form field theories}},
  journal = {Physical Review D},
  year = {2024},
  volume = {110},
  pages = {084036},
  doi = {10.1103/PhysRevD.110.084036},
  eprint = {2406.15321},
  archivePrefix = {arXiv},
  url = {https://arxiv.org/html/2406.15321v1}
}

@article{GermaniKehagias2009PInflation,
  author = {Germani, Cristiano and Kehagias, Alex},
  title = {{P-nflation: generating cosmic Inflation with p-forms}},
  journal = {Journal of Cosmology and Astroparticle Physics},
  volume = {03},
  number = {03},
  pages = {028},
  year = {2009},
  doi = {10.1088/1475-7516/2009/03/028},
  eprint = {0902.3667},
  archivePrefix = {arXiv},
  url = {https://arxiv.org/abs/0902.3667}
}

@article{KoivistoMotaPitrou2009,
  author = {Koivisto, Tomi S. and Mota, David F. and Pitrou, Cyril},
  title = {{Inflation from N-Forms and its stability}},
  journal = {Journal of High Energy Physics},
  year = {2009},
  volume = {09},
  pages = {092},
  doi = {10.1088/1126-6708/2009/09/092},
  eprint = {0903.4158},
  archivePrefix = {arXiv},
  url = {https://arxiv.org/html/0903.4158v2}
}

@article{OhashiSodaTsujikawa2013TwoForm,
  author = {Ohashi, Junko and Soda, Jiro and Tsujikawa, Shinji},
  title = {{Anisotropic Non-Gaussianity from a Two-Form Field}},
  journal = {Physical Review D},
  volume = {87},
  pages = {083520},
  year = {2013},
  doi = {10.1103/PhysRevD.87.083520},
  eprint = {1303.7340},
  archivePrefix = {arXiv},
  url = {https://arxiv.org/abs/1303.7340}
}

@article{AashishPadhyPandaRana2018,
  author = {Aashish, Sandeep and Padhy, Abhilash and Panda, Sukanta and Rana, Arun},
  title = {{Inflation with an antisymmetric tensor field}},
  journal = {The European Physical Journal C},
  volume = {78},
  pages = {887},
  year = {2018},
  doi = {10.1140/epjc/s10052-018-6366-z},
  eprint = {1808.04315},
  archivePrefix = {arXiv},
  primaryClass = {gr-qc},
  url = {https://arxiv.org/abs/1808.04315}
}

@article{AashishPadhyPanda2019Instabilities,
  author = {Aashish, Sandeep and Padhy, Abhilash and Panda, Sukanta},
  title = {{Avoiding instabilities in antisymmetric tensor field driven inflation}},
  journal = {The European Physical Journal C},
  volume = {79},
  pages = {784},
  year = {2019},
  doi = {10.1140/epjc/s10052-019-7308-0},
  eprint = {1901.10959},
  archivePrefix = {arXiv},
  url = {https://arxiv.org/abs/1901.10959}
}

@article{BeltranAlmeidaEtAl2019DarkEnergy,
  author = {Beltr{\'a}n Almeida, Juan P. and Guarnizo, Alejandro and Kase, Ryotaro and Tsujikawa, Shinji and Valenzuela-Toledo, C{\'e}sar A.},
  title = {{Anisotropic 2-form dark energy}},
  journal = {Physics Letters B},
  volume = {793},
  pages = {396--404},
  year = {2019},
  doi = {10.1016/j.physletb.2019.05.008},
  eprint = {1902.05846},
  archivePrefix = {arXiv},
  url = {https://arxiv.org/abs/1902.05846}
}

@article{CapanelliEtAl2024KRParticles,
  author = {Capanelli, Christian and Jenks, Leah and Kolb, Edward W. and McDonough, Evan},
  title = {{Cosmological implications of {Kalb-Ramond}-like particles}},
  journal = {Journal of High Energy Physics},
  year = {2024},
  volume = {06},
  pages = {075},
  doi = {10.1007/JHEP06(2024)075},
  eprint = {2309.02485},
  archivePrefix = {arXiv},
  url = {https://arxiv.org/html/2309.02485}
}

@article{Seifert2010TensorMonopole,
  author = {Seifert, Michael D.},
  title = {{Monopole solution in a {Lorentz}-violating field theory}},
  journal = {Physical Review Letters},
  year = {2010},
  volume = {105},
  pages = {201601},
  doi = {10.1103/PhysRevLett.105.201601},
  eprint = {1008.0324},
  archivePrefix = {arXiv},
  url = {https://arxiv.org/abs/1008.0324}
}

@article{MavromatosSarkar2017KRMonopoles,
  author = {Mavromatos, N. E. and Sarkar, Sarben},
  title = {{Magnetic monopoles from global monopoles in the presence of a Kalb-Ramond field}},
  journal = {Physical Review D},
  volume = {95},
  pages = {104025},
  year = {2017},
  doi = {10.1103/PhysRevD.95.104025},
  eprint = {1607.01315},
  archivePrefix = {arXiv},
  url = {https://arxiv.org/abs/1607.01315}
}

@article{MavromatosSarkar2018RegularizedKR,
  author = {Mavromatos, N. E. and Sarkar, Sarben},
  title = {{Regularized Kalb-Ramond magnetic monopole with finite energy}},
  journal = {Physical Review D},
  volume = {97},
  pages = {125010},
  year = {2018},
  doi = {10.1103/PhysRevD.97.125010},
  eprint = {1804.01702},
  archivePrefix = {arXiv},
  url = {https://arxiv.org/abs/1804.01702}
}

@article{Ramazanoglu2019PFormGrowth,
  author = {Ramazano{\u g}lu, Fethi M{\"u}bin},
  title = {{Various paths to the spontaneous growth of {$p$}-form fields}},
  journal = {Turkish Journal of Physics},
  year = {2019},
  volume = {43},
  number = {6},
  pages = {586--596},
  doi = {10.3906/fiz-1908-8},
  url = {https://journals.tubitak.gov.tr/physics/vol43/iss6/7/}
}

@article{ChakrabortySenGupta2018,
  author = {Chakraborty, Sumanta and SenGupta, Soumitra},
  title = {{Packing extra mass in compact stellar structures: An interplay between {Kalb-Ramond} field and extra dimensions}},
  journal = {Journal of Cosmology and Astroparticle Physics},
  volume = {05},
  number = {05},
  pages = {032},
  year = {2018},
  doi = {10.1088/1475-7516/2018/05/032},
  eprint = {1708.08315},
  archivePrefix = {arXiv},
  url = {https://doi.org/10.1088/1475-7516/2018/05/032}
}

@article{BowickEtAl1988AxionicBlackHoles,
  author = {Bowick, Mark J. and Giddings, Steven B. and Harvey, Jeffrey A. and Horowitz, Gary T. and Strominger, Andrew},
  title = {{Axionic Black Holes and an Aharonov-Bohm Effect for Strings}},
  journal = {Physical Review Letters},
  volume = {61},
  pages = {2823--2826},
  year = {1988},
  doi = {10.1103/PhysRevLett.61.2823},
  url = {https://doi.org/10.1103/PhysRevLett.61.2823}
}

@article{HorowitzStrominger1991BlackStrings,
  author = {Horowitz, Gary T. and Strominger, Andrew},
  title = {{Black strings and p-branes}},
  journal = {Nuclear Physics B},
  volume = {360},
  pages = {197--209},
  year = {1991},
  doi = {10.1016/0550-3213(91)90440-9},
  url = {https://doi.org/10.1016/0550-3213(91)90440-9}
}

@article{HorneHorowitz1992BlackString,
  author = {Horne, James H. and Horowitz, Gary T.},
  title = {{Exact Black String Solutions in Three Dimensions}},
  journal = {Nuclear Physics B},
  volume = {368},
  pages = {444--462},
  year = {1992},
  doi = {10.1016/0550-3213(92)90536-K},
  eprint = {hep-th/9108001},
  archivePrefix = {arXiv},
  url = {https://arxiv.org/abs/hep-th/9108001}
}

@article{Sen1992RotatingBlackHole,
  author = {Sen, Ashoke},
  title = {{Rotating charged black hole solution in heterotic string theory}},
  journal = {Physical Review Letters},
  volume = {69},
  pages = {1006},
  year = {1992},
  doi = {10.1103/PhysRevLett.69.1006},
  eprint = {hep-th/9204046},
  archivePrefix = {arXiv},
  url = {https://arxiv.org/abs/hep-th/9204046}
}

@article{SenGuptaSur2001KRBackground,
  author = {SenGupta, Soumitra and Sur, Saurabh},
  title = {{Spherically symmetric solutions of gravitational field equations in Kalb-Ramond background}},
  journal = {Physics Letters B},
  volume = {521},
  pages = {350--356},
  year = {2001},
  doi = {10.1016/S0370-2693(01)01238-2},
  eprint = {gr-qc/0102095},
  archivePrefix = {arXiv},
  url = {https://arxiv.org/abs/gr-qc/0102095}
}

@article{KarSenGuptaSur2003KRGeodesics,
  author = {Kar, Sayan and SenGupta, Soumitra and Sur, Saurabh},
  title = {{Static, spherically symmetric solutions, gravitational lensing, and perihelion precession in Einstein-Kalb-Ramond theory}},
  journal = {Physical Review D},
  volume = {67},
  pages = {044005},
  year = {2003},
  doi = {10.1103/PhysRevD.67.044005},
  eprint = {hep-th/0210176},
  archivePrefix = {arXiv},
  url = {https://arxiv.org/abs/hep-th/0210176}
}

@article{SurDasSenGupta2005DilatonAxion,
  author = {Sur, Sourav and Das, Saurya and SenGupta, Soumitra},
  title = {{Charged black holes in generalized dilaton-axion gravity}},
  journal = {Journal of High Energy Physics},
  volume = {10},
  number = {10},
  pages = {064},
  year = {2005},
  doi = {10.1088/1126-6708/2005/10/064},
  eprint = {hep-th/0508150},
  archivePrefix = {arXiv},
  url = {https://arxiv.org/abs/hep-th/0508150}
}

@article{LessaSilvaMalufAlmeida2020,
  author = {Lessa, L. A. and Silva, J. E. G. and Maluf, R. V. and Almeida, C. A. S.},
  title = {{Modified black hole solution with a background {Kalb-Ramond} field}},
  journal = {The European Physical Journal C},
  volume = {80},
  pages = {335},
  year = {2020},
  doi = {10.1140/epjc/s10052-020-7902-1},
  url = {https://doi.org/10.1140/epjc/s10052-020-7902-1}
}

@article{YangChenDuanZhao2023KRBlackHoles,
  author = {Yang, Ke and Chen, Yue-Zhe and Duan, Zheng-Qiao and Zhao, Ju-Ying},
  title = {{Static and spherically symmetric black holes in gravity with a background Kalb-Ramond field}},
  journal = {Physical Review D},
  volume = {108},
  pages = {124004},
  year = {2023},
  doi = {10.1103/PhysRevD.108.124004},
  eprint = {2308.06613},
  archivePrefix = {arXiv},
  url = {https://arxiv.org/abs/2308.06613}
}

@article{DuanZhaoYang2024ChargedKR,
  author = {Duan, Zheng-Qiao and Zhao, Ju-Ying and Yang, Ke},
  title = {{Electrically charged black holes in gravity with a background Kalb-Ramond field}},
  journal = {The European Physical Journal C},
  volume = {84},
  pages = {798},
  year = {2024},
  doi = {10.1140/epjc/s10052-024-13188-5},
  eprint = {2310.13555},
  archivePrefix = {arXiv},
  url = {https://arxiv.org/abs/2310.13555}
}

@article{Asrat2025KalbRamondBoundary,
  author = {Asrat, Meseret},
  title = {{Kalb-Ramond field, black holes and black strings in (2 + 1)D}},
  journal = {Journal of High Energy Physics},
  volume = {08},
  pages = {135},
  year = {2025},
  doi = {10.1007/JHEP08(2025)135},
  eprint = {2410.07580},
  archivePrefix = {arXiv},
  url = {https://doi.org/10.1007/JHEP08(2025)135}
}

@article{GiddingsStrominger1988AxionTopology,
  author = {Giddings, Steven B. and Strominger, Andrew},
  title = {{Axion-induced topology change in quantum gravity and string theory}},
  journal = {Nuclear Physics B},
  volume = {306},
  pages = {890--907},
  year = {1988},
  doi = {10.1016/0550-3213(88)90446-4},
  url = {https://doi.org/10.1016/0550-3213(88)90446-4}
}

@article{LessaEtAl2021KRWormhole,
  author = {Lessa, L. A. and Oliveira, R. and Silva, J. E. G. and Almeida, C. A. S.},
  title = {{Traversable wormhole solution with a background Kalb-Ramond field}},
  journal = {Annals of Physics},
  volume = {433},
  pages = {168604},
  year = {2021},
  doi = {10.1016/j.aop.2021.168604},
  eprint = {2010.05298},
  archivePrefix = {arXiv},
  url = {https://arxiv.org/abs/2010.05298}
}

@article{GuoTanLiu2024KRQuasinormal,
  author = {Guo, Wen-Di and Tan, Qin and Liu, Yu-Xiao},
  title = {{Quasinormal modes and greybody factor of a Lorentz-violating black hole}},
  journal = {Journal of Cosmology and Astroparticle Physics},
  volume = {07},
  number = {07},
  pages = {008},
  year = {2024},
  doi = {10.1088/1475-7516/2024/07/008},
  eprint = {2312.16605},
  archivePrefix = {arXiv},
  url = {https://arxiv.org/abs/2312.16605}
}

@article{BaruahEtAl2025KRMonopoleQNM,
  author = {Baruah, Anshuman and Sekhmani, Yassine and Maurya, Sunil Kumar and Deshamukhya, Atri and Jasim, Mahmood Khalid},
  title = {{Quasinormal modes, greybody factors, and Hawking radiation sparsity of black holes influenced by a global monopole charge in Kalb-Ramond gravity}},
  journal = {Journal of Cosmology and Astroparticle Physics},
  volume = {08},
  pages = {023},
  year = {2025},
  doi = {10.1088/1475-7516/2025/08/023},
  eprint = {2502.13496},
  archivePrefix = {arXiv},
  url = {https://arxiv.org/abs/2502.13496}
}

@article{DengEtAl2026SlowRotatingKRQNM,
  author = {Deng, Weike and Liu, Wentao and Xiao, Kui and Jing, Jiliang},
  title = {{Quasinormal modes of scalar, electromagnetic, and gravitational perturbations in slowly rotating Kalb-Ramond black holes}},
  journal = {The European Physical Journal C},
  volume = {86},
  pages = {232},
  year = {2026},
  doi = {10.1140/epjc/s10052-026-15470-0},
  eprint = {2511.19553},
  archivePrefix = {arXiv},
  url = {https://arxiv.org/abs/2511.19553}
}

@article{XiaLongGongPanJing2026,
  author = {Xia, Zhong-Wu and Long, Sheng and Gong, Huajie and Pan, Qiyuan and Jing, Jiliang},
  title = {{Scalar perturbation around a rotating {Kalb-Ramond} {BTZ} black hole}},
  journal = {Science China Physics, Mechanics \& Astronomy},
  volume = {69},
  pages = {260411},
  year = {2026},
  doi = {10.1007/s11433-025-2921-y},
  url = {https://doi.org/10.1007/s11433-025-2921-y}
}

@article{JuniorEtAl2025KRPeriodicOrbits,
  author = {Junior, Ednaldo L. B. and Junior, Jose Tarciso S. S. and Lobo, Francisco S. N. and Rodrigues, Manuel E. and Rubiera-Garcia, Diego and Dias da Silva, Luis F. and Vieira, Henrique A.},
  title = {{Periodical orbits and waveforms with spontaneous Lorentz symmetry-breaking in Kalb--Ramond gravity}},
  journal = {The European Physical Journal C},
  volume = {85},
  pages = {557},
  year = {2025},
  doi = {10.1140/epjc/s10052-025-14299-3},
  eprint = {2412.00769},
  archivePrefix = {arXiv},
  primaryClass = {gr-qc},
  url = {https://link.springer.com/article/10.1140/epjc/s10052-025-14299-3}
}

@article{Kaup1968Geon,
  author = {Kaup, David J.},
  title = {{Klein-Gordon Geon}},
  journal = {Physical Review},
  volume = {172},
  pages = {1331},
  year = {1968},
  doi = {10.1103/PhysRev.172.1331},
  url = {https://doi.org/10.1103/PhysRev.172.1331}
}

@article{RuffiniBonazzola1969,
  author = {Ruffini, Remo and Bonazzola, Silvano},
  title = {{Systems of Self-Gravitating Particles in General Relativity and the Concept of an Equation of State}},
  journal = {Physical Review},
  volume = {187},
  pages = {1767},
  year = {1969},
  doi = {10.1103/PhysRev.187.1767},
  url = {https://doi.org/10.1103/PhysRev.187.1767}
}

@article{ColpiShapiroWasserman1986,
  author = {Colpi, Monica and Shapiro, Stuart L. and Wasserman, Ira},
  title = {{Boson Stars: Gravitational Equilibria of Self-Interacting Scalar Fields}},
  journal = {Physical Review Letters},
  volume = {57},
  pages = {2485},
  year = {1986},
  doi = {10.1103/PhysRevLett.57.2485},
  url = {https://doi.org/10.1103/PhysRevLett.57.2485}
}

@article{FriedbergLeePang1987ScalarSoliton,
  author = {Friedberg, R. and Lee, T. D. and Pang, Y.},
  title = {{Scalar soliton stars and black holes}},
  journal = {Physical Review D},
  volume = {35},
  pages = {3658},
  year = {1987},
  doi = {10.1103/PhysRevD.35.3658},
  url = {https://doi.org/10.1103/PhysRevD.35.3658}
}

@article{BritoEtAl2016ProcaStars,
  author = {Brito, Richard and Cardoso, Vitor and Herdeiro, Carlos A. R. and Radu, Eugen},
  title = {{Proca stars: Gravitating Bose-Einstein condensates of massive spin 1 particles}},
  journal = {Physics Letters B},
  volume = {752},
  pages = {291--295},
  year = {2016},
  doi = {10.1016/j.physletb.2015.11.051},
  eprint = {1508.05395},
  archivePrefix = {arXiv},
  url = {https://arxiv.org/abs/1508.05395}
}

@article{FinsterSmollerYau1999EinsteinDirac,
  author = {Finster, Felix and Smoller, Joel and Yau, Shing-Tung},
  title = {{Particle-Like Solutions of the Einstein-Dirac Equations}},
  journal = {Physical Review D},
  volume = {59},
  pages = {104020},
  year = {1999},
  doi = {10.1103/PhysRevD.59.104020},
  eprint = {gr-qc/9801079},
  archivePrefix = {arXiv},
  url = {https://arxiv.org/abs/gr-qc/9801079}
}

@article{PalenzuelaEtAl2007HeadOn,
  author = {Palenzuela, C. and Olabarrieta, I. and Lehner, L. and Liebling, S. L.},
  title = {{Head-on collisions of boson stars}},
  journal = {Physical Review D},
  volume = {75},
  pages = {064005},
  year = {2007},
  doi = {10.1103/PhysRevD.75.064005},
  eprint = {gr-qc/0612067},
  archivePrefix = {arXiv},
  url = {https://arxiv.org/abs/gr-qc/0612067}
}

@article{KesdenGairKamionkowski2005HorizonlessInspiral,
  author = {Kesden, Michael and Gair, Jonathan and Kamionkowski, Marc},
  title = {{Gravitational-wave signature of an inspiral into a supermassive horizonless object}},
  journal = {Physical Review D},
  year = {2005},
  volume = {71},
  pages = {044015},
  doi = {10.1103/PhysRevD.71.044015},
  eprint = {astro-ph/0411478},
  archivePrefix = {arXiv},
  url = {https://arxiv.org/abs/astro-ph/0411478}
}

@article{SennettEtAl2017TidalBosonStars,
  author = {Sennett, Noah and Hinderer, Tanja and Steinhoff, Jan and Buonanno, Alessandra and Ossokine, Serguei},
  title = {{Distinguishing boson stars from black holes and neutron stars from tidal interactions in inspiraling binary systems}},
  journal = {Physical Review D},
  volume = {96},
  pages = {024002},
  year = {2017},
  doi = {10.1103/PhysRevD.96.024002},
  eprint = {1704.08651},
  archivePrefix = {arXiv},
  url = {https://arxiv.org/abs/1704.08651}
}

@article{GundersonJensen1993BransDicke,
  author = {Gunderson, Mark A. and Jensen, Lars Gerhard},
  title = {{Boson Stars in the Brans-Dicke Gravitational Theories}},
  journal = {Physical Review D},
  volume = {48},
  pages = {5628--5633},
  year = {1993},
  doi = {10.1103/PhysRevD.48.5628},
  eprint = {astro-ph/9308014},
  archivePrefix = {arXiv},
  url = {https://arxiv.org/abs/astro-ph/9308014}
}

@article{Torres1997ScalarTensorBosonStars,
  author = {Torres, Diego F.},
  title = {{Boson Stars in General Scalar-Tensor Gravitation: Equilibrium Configurations}},
  journal = {Physical Review D},
  volume = {56},
  pages = {3478--3484},
  year = {1997},
  doi = {10.1103/PhysRevD.56.3478},
  eprint = {gr-qc/9704006},
  archivePrefix = {arXiv},
  url = {https://arxiv.org/abs/gr-qc/9704006}
}

@article{RuizEtAl2012,
  author = {Ruiz, Milton and Degollado, Juan Carlos and Alcubierre, Miguel and N{\'u}{\~n}ez, Dar{\'i}o and Salgado, Marcelo},
  title = {{Induced scalarization in boson stars and scalar gravitational radiation}},
  journal = {Physical Review D},
  volume = {86},
  pages = {104044},
  year = {2012},
  doi = {10.1103/PhysRevD.86.104044},
  eprint = {1207.6142},
  archivePrefix = {arXiv},
  url = {https://arxiv.org/abs/1207.6142}
}

@article{Evstafyeva2023ScalarTensorBosonStars,
  author = {Evstafyeva, Tamara and Ro{\c{s}}ca-Mead, Roxana and Sperhake, Ulrich and Br{\"u}gmann, Bernd},
  title = {{Boson stars in massless and massive scalar-tensor gravity}},
  journal = {Physical Review D},
  volume = {108},
  number = {10},
  pages = {104064},
  year = {2023},
  doi = {10.1103/PhysRevD.108.104064},
  url = {https://journals.aps.org/prd/pdf/10.1103/PhysRevD.108.104064}
}

@article{MasoFerrandoEtAl2021PalatiniBosonStars,
  author = {Mas{\'o}-Ferrando, Andreu and Sanchis-Gual, Nicolas and Font, Jos{\'e} A. and Olmo, Gonzalo J.},
  title = {{Boson stars in Palatini f(R) gravity}},
  journal = {Classical and Quantum Gravity},
  volume = {38},
  pages = {194003},
  year = {2021},
  doi = {10.1088/1361-6382/ac1fd0},
  eprint = {2103.15705},
  archivePrefix = {arXiv},
  url = {https://arxiv.org/abs/2103.15705}
}

@article{BaibhavMaity2017HigherDerivative,
  author = {Baibhav, Vishal and Maity, Debaprasad},
  title = {{Boson Stars in Higher Derivative Gravity}},
  journal = {Physical Review D},
  volume = {95},
  pages = {024027},
  year = {2017},
  doi = {10.1103/PhysRevD.95.024027},
  eprint = {1609.07225},
  archivePrefix = {arXiv},
  url = {https://arxiv.org/abs/1609.07225}
}

@article{IlijicSossich2020FTBosonStars,
  author = {Iliji{\'c}, Sa{\v s}a and Sossich, Marko},
  title = {{Boson stars in f(T) extended theory of gravity}},
  journal = {Physical Review D},
  volume = {102},
  pages = {084019},
  year = {2020},
  doi = {10.1103/PhysRevD.102.084019},
  eprint = {2007.12451},
  archivePrefix = {arXiv},
  url = {https://arxiv.org/abs/2007.12451}
}

@article{LiuHuangWangYang2026,
  author = {Liu, Mao-Jiang and Huang, Long-Xing and Wang, Yong-Qiang and Yang, Ke},
  title = {{Boson stars in Bumblebee gravity and their gravitational waveforms from extreme-mass-ratio inspirals}},
  journal = {The European Physical Journal C},
  volume = {86},
  pages = {651},
  year = {2026},
  doi = {10.1140/epjc/s10052-026-15896-6},
  eprint = {2512.19581},
  archivePrefix = {arXiv},
  url = {https://doi.org/10.1140/epjc/s10052-026-15896-6}
}

@article{IyerWald1994,
  author = {Iyer, Vivek and Wald, Robert M.},
  title = {{Some properties of the Noether charge and a proposal for dynamical black hole entropy}},
  journal = {Physical Review D},
  volume = {50},
  pages = {846--864},
  year = {1994},
  doi = {10.1103/PhysRevD.50.846},
  eprint = {gr-qc/9403028},
  archivePrefix = {arXiv},
  url = {https://arxiv.org/abs/gr-qc/9403028}
}

@article{Foster2006NoetherCharges,
  author = {Foster, Brendan Z.},
  title = {{Noether charges and black hole mechanics in {Einstein-aether} theory}},
  journal = {Physical Review D},
  year = {2006},
  volume = {73},
  pages = {024005},
  doi = {10.1103/PhysRevD.73.024005},
  eprint = {gr-qc/0509121},
  archivePrefix = {arXiv},
  url = {https://arxiv.org/abs/gr-qc/0509121}
}

@article{Hayward1996SphericalEnergy,
  author = {Hayward, Sean A.},
  title = {{Gravitational energy in spherical symmetry}},
  journal = {Physical Review D},
  volume = {53},
  pages = {1938--1949},
  year = {1996},
  doi = {10.1103/PhysRevD.53.1938},
  eprint = {gr-qc/9408002},
  archivePrefix = {arXiv},
  url = {https://arxiv.org/html/gr-qc/9408002v2}
}

@article{ReidChoptuik2016DefectStatic,
  author = {Reid, Graham D. and Choptuik, Matthew W.},
  title = {{Nonminimally coupled topological-defect boson stars: Static solutions}},
  journal = {Physical Review D},
  year = {2016},
  volume = {93},
  pages = {044022},
  doi = {10.1103/PhysRevD.93.044022},
  url = {https://laplace.physics.ubc.ca/Group/Papers/PRD-93-044022-2016.pdf}
}

@article{ShampineMuirXu2006Bvp,
  author = {Shampine, Lawrence F. and Muir, Paul H. and Xu, Hui},
  title = {{A User-Friendly Fortran BVP Solver}},
  journal = {Journal of Numerical Analysis, Industrial and Applied Mathematics},
  year = {2006},
  volume = {1},
  pages = {201--217},
  url = {https://cs.smu.ca/~muir/BVP_SOLVER_Files/ShampineMuirXu2006.pdf}
}

@article{MarunovicMurkovic2014DefectBosonStar,
  author = {Marunovi{\'c}, Anja and Murkovi{\'c}, Miljenko},
  title = {{A novel black hole mimicker: a boson star and a global monopole nonminimally coupled to gravity}},
  journal = {Classical and Quantum Gravity},
  year = {2014},
  volume = {31},
  pages = {045010},
  doi = {10.1088/0264-9381/31/4/045010},
  eprint = {1308.6489},
  archivePrefix = {arXiv},
  url = {https://arxiv.org/abs/1308.6489}
}

@article{BabakEtAl2007Kludge,
  author = {Babak, Stanislav and Fang, Hua and Gair, Jonathan R. and Glampedakis, Kostas and Hughes, Scott A.},
  title = {{{Kludge} gravitational waveforms for a test-body orbiting a {Kerr} black hole}},
  journal = {Physical Review D},
  volume = {75},
  pages = {024005},
  report = {[Erratum: \href{https://doi.org/10.1103/PhysRevD.77.049902}{Phys. Rev. D {\bfseries 77} (2008) 049902}]},
  year = {2007},
  doi = {10.1103/PhysRevD.75.024005},
  eprint = {gr-qc/0607007},
  archivePrefix = {arXiv},
  url = {https://arxiv.org/abs/gr-qc/0607007}
}

@article{RobsonCornishLiu2019,
  author = {Robson, Travis and Cornish, Neil J. and Liu, Chang},
  title = {{The construction and use of LISA sensitivity curves}},
  journal = {Classical and Quantum Gravity},
  volume = {36},
  number = {10},
  pages = {105011},
  year = {2019},
  doi = {10.1088/1361-6382/ab1101},
  eprint = {1803.01944},
  archivePrefix = {arXiv},
  url = {https://arxiv.org/html/1803.01944v2}
}
\end{document}